\documentclass[12pt,a4paper]{article}
\usepackage[a4paper,margin=2.5cm]{geometry}
\usepackage{amsmath,amssymb,bm}
\usepackage[T1]{fontenc}
\usepackage{lmodern}
\usepackage{graphicx}
\usepackage{pdfpages}
\usepackage{array}
\usepackage{setspace}
\usepackage{authblk}
\usepackage[dvipsnames]{xcolor}
\usepackage[numbers,sort&compress]{natbib}
\usepackage[font={small},labelfont=bf,labelsep=period,justification=justified]{caption}
\usepackage[colorlinks=true,linkcolor=blue,citecolor=blue,urlcolor=blue]{hyperref}
\newcommand{\n}{\mathbf n}
\newcommand{\bs}{\bm\sigma}

\title{Antiferromagnetic skyrmions trap interlayer excitons at commensurate van der Waals interfaces}
\author[1,2]{Selcuk S\"ozeri\thanks{Corresponding author: selcuk.soezeri@physik.uni-halle.de}}
\author[2,3]{Karim Rezouali}
\author[1]{Samir Lounis}
\affil[1]{Institute of Physics and Halle-Berlin-Regensburg Cluster of Excellence CCE, Martin-Luther-University Halle-Wittenberg, 06099 Halle (Saale), Germany}
\affil[2]{Faculty of Physics and CENIDE, University of Duisburg-Essen, D-47053 Duisburg, Germany}
\affil[3]{Laboratoire de Physique Th\'eorique, Facult\'e des Sciences Exactes, Universit\'e de Bejaia, 06000 Bejaia, Algeria}
\date{}

\begin{document}
\maketitle

\begin{abstract}
Antiferromagnetic (AFM) skyrmions produce no stray field and carry no net topological charge, which makes them attractive for data storage but difficult to detect. We show that they can trap interlayer excitons in an adjacent transition-metal dichalcogenide (TMD) heterobilayer, provided that the magnetic and semiconductor lattices are commensurate. At an incommensurate interface the two sublattices compensate each other, and the exciton is bound by only about 15\,$\mu$eV. At a commensurate interface, such as a $\sqrt3\times\sqrt3$ registry, the staggered exchange field couples the $K$ and $K'$ valleys of the semiconductor directly. The skyrmion wall then becomes a ring-shaped trap, about 1\,meV deep for a valley mixing of a few meV, as expected from proximity exchange. The trapped excitons carry a fingerprint of the skyrmion. Because the valley mixing transfers one unit of angular momentum between $K$ and $K'$, their angular momentum is half-integer and their levels form symmetry-protected doublets. In absorption with light carrying orbital angular momentum, the two circular polarizations then give mirror images of each other, which distinguishes a compensated skyrmion from a ferromagnetic one and from a trap of nonmagnetic origin. We translate these results into design rules for the heterostructure and the antiferromagnet: skyrmion radii of 10--30\,nm, an effective lattice mismatch below 0.3\%, and exciton linewidths of about 0.1\,meV.
\end{abstract}


\section{Introduction}
Antiferromagnetic (AFM) skyrmions can be viewed as two ferromagnetic (FM) skyrmions of opposite topological charge living on interpenetrating sublattices. Because the two charges cancel, AFM skyrmions produce no stray field and move fast, with little or no skyrmion Hall effect~\cite{zhang2016afm,barker2016,aldarawsheh2024}. These are exactly the properties one wishes for in racetrack-type devices. They come at a price: the common imaging techniques rely on a stray field or a net magnetization, and an AFM skyrmion offers neither. AFM skyrmions have nevertheless been stabilized in synthetic antiferromagnets~\cite{legrand2020,bhukta2025}, observed as half-skyrmions and bimerons~\cite{jani2021} and as fractional skyrmion lattices~\cite{gao2020} in bulk antiferromagnets, and predicted as intrinsic textures in ultrathin metallic films~\cite{aldarawsheh2022,aldarawsheh2024}. How to see them remains an open problem.

Van der Waals heterostructures offer a natural way to look at a magnet through the excitons of a neighbouring semiconductor. A monolayer transition-metal dichalcogenide (TMD) stacked on a two-dimensional ferromagnet has its $K$ and $K'$ valleys split by a proximity exchange field equivalent to about ten tesla~\cite{zhong2017}, and resonant spectroscopy resolves this splitting~\cite{ciorciaro2020,lyons2020}. Layered antiferromagnetic insulators keep their N\'eel order down to a few layers~\cite{kim2019mnps3}, shift the excitons of an adjacent TMD below the N\'eel temperature~\cite{onga2020}, and are predicted to split its valleys~\cite{dutta2026,wrzos2026}. Interlayer excitons in TMD heterobilayers, with electron and hole in different layers, live for nanoseconds and longer~\cite{rivera2015,miller2017}. Excitons in TMDs can also be addressed with light carrying orbital angular momentum (OAM)~\cite{kesarwani2022,peng2022}, and tip-enhanced photoluminescence images them with a resolution below 20\,nm~\cite{park2018,koo2023}.

\begin{figure}[tbp]
\centering
\includegraphics[width=\textwidth]{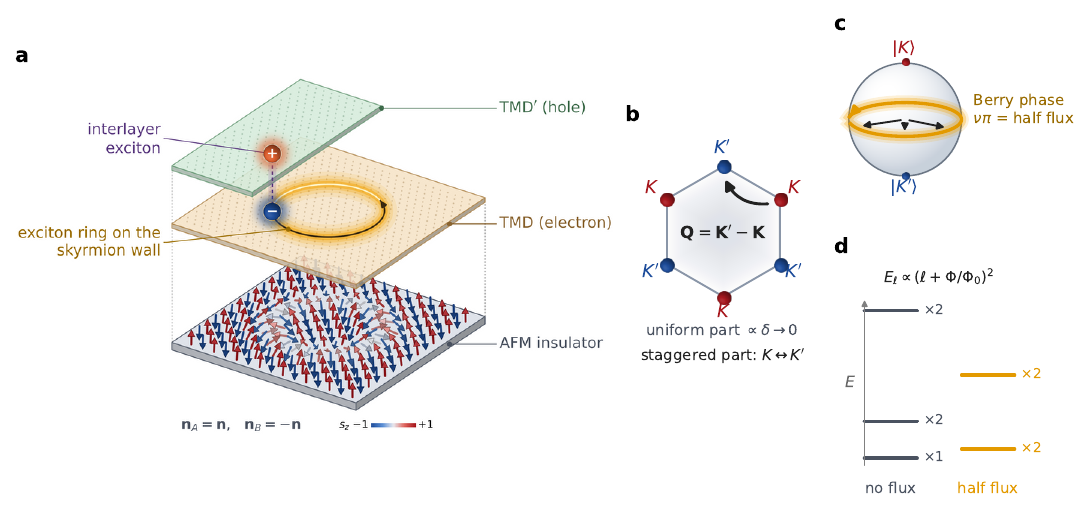}
\caption{Mechanism and regimes. (a) An interlayer exciton (electron in the TMD, hole in TMD$'$) on a compensated AFM insulator hosting a skyrmion ($\n_{\rm A}=\n$, $\n_{\rm B}=-\n$). The proximity exchange traps the electron in a ring on the skyrmion wall; one turn around the ring advances the in-plane N\'eel azimuth by $2\pi\nu$. (b) The uniform part of the exchange is proportional to the sublattice imbalance $\delta$ and vanishes at a compensated interface. The staggered part, with $\mathbf Q=\mathbf K'-\mathbf K$, mixes the valleys at a commensurate interface. (c) In the wall, the valley pseudospin lies in the plane and winds $\nu$ times around the equator per turn. (d) As a result, the rotor levels change from $\ell^2$ to $(\ell+\frac12)^2$, with a doubly degenerate ground state.
}
\label{fig:concept}
\end{figure}

In a previous work we studied excitons coupled to FM skyrmions~\cite{rezouali2026}. There, the carrier spin follows the magnetization and the exciton feels an emergent magnetic flux. In a compensated magnet one expects this flux to disappear, and one may wonder whether the exciton notices the AFM skyrmion at all. For conduction electrons moving \emph{inside} an AFM skyrmion crystal, the opposite emergent fields of the two sublattices turn the topological Hall effect into a topological spin Hall effect~\cite{gobel2017}. An exciton in a neighbouring layer is in a different position. It belongs to neither sublattice and feels the texture through a proximity coupling that averages over many magnetic sites. Can such a coupling hold on to an exciton at all? We will show that the answer is decided by how the two lattices sit on each other (Figure~\ref{fig:concept}).

If the lattices are incommensurate, the exciton barely notices the skyrmion: the two sublattices compensate each other, and the remaining potential binds the exciton by only about 15\,$\mu$eV. If they are commensurate, the alternating magnetization couples the two valleys of the semiconductor, and the skyrmion wall becomes a ring-shaped trap about 1\,meV deep. A compensated skyrmion, invisible to magnetic probes, thus traps excitons, much like the moir\'e and strain traps that localize interlayer excitons in TMD heterobilayers~\cite{seyler2019,montblanch2021}, but with a position that is set by the magnetic texture and can in principle be moved by a current.

A trap alone does not tell where it comes from. Here the valley mixing also provides a fingerprint. Because the N\'eel vector rotates once around the skyrmion, the coupling hands over one unit of angular momentum each time it moves the exciton from one valley to the other. The trapped exciton therefore carries angular momentum $\ell$ in one valley and $\ell+1$ in the other, and rotates as if its angular momentum were half-integer. Its levels pair up into degenerate doublets, and the two circular polarizations of light see mirror-image spectra of orbital angular momentum, a pattern that neither a ferromagnetic skyrmion nor a trap of nonmagnetic origin produces. The underlying mechanism, a pseudospin that winds around a ring and makes the orbital motion half-integer, is familiar from textured mesoscopic rings~\cite{loss1990} and from the surface states of topological-insulator nanowires~\cite{bardarson2010,zhang2010}. What is new here is that, for excitons, it is switched on by the registry of a van der Waals interface and can be read out optically. In the following we derive the coupling between antiferromagnet and exciton, treat the incommensurate and commensurate cases, show how the trapped states acquire half-integer angular momentum, discuss how robust and how visible this signature is, and finally ask what an experiment would require.

\section{What the semiconductor sees of an antiferromagnet}
We consider a carrier in the semiconductor with valley index $\tau=\pm1$, spin $\mathbf s=\bs/2$ and Ising spin--orbit coupling $\lambda_c$, which splits the two spin states in each valley by $2\lambda_c$, with opposite sign in $K$ and $K'$. The carrier couples to the moments of the AFM layer at the interface,
\begin{equation}
H=\varepsilon(\mathbf p)+\lambda_c\tau\sigma_z+\sum_j J(\mathbf r-\mathbf R_j)\,\eta_j\,\n(\mathbf R_j)\cdot\mathbf s ,
\label{eq:H}
\end{equation}
where $\n$ is the N\'eel vector and $\eta_j=+1$ ($-1$) on sublattice A (B). Seen from the semiconductor, this exchange field has two parts (Figure~\ref{fig:concept}b). The first is uniform, $\bar J\delta\,\n(\mathbf r)$, and survives only through an imbalance $\delta=(J_{\rm A}-J_{\rm B})/(J_{\rm A}+J_{\rm B})$ between the effective couplings of the two sublattices. This imbalance depends on where the magnetic atoms sit relative to the semiconductor lattice, which we call the registry. The second part alternates from site to site, $J_{\mathbf Q}e^{i\mathbf Q\cdot\mathbf r}\n(\mathbf r)$, and carries the wave vectors $\mathbf Q$ of the AFM order.

The uniform part acts like a weak ferromagnet. The staggered part transfers a momentum $\mathbf Q$ to the carrier, so it can act at first order only if $\mathbf Q$ connects two band edges. Otherwise it enters in pairs, $\propto|J_{\mathbf Q}|^2$, which are even in $\n$ and cannot distinguish $\n$ from $-\n$. As a result, every effect that is odd in $\n$, including the emergent magnetic field and the skyrmion number, comes with a factor $\delta$ (Methods). For a compensated antiferromagnet this factor is small, and the emergent flux known from FM skyrmions is effectively switched off: it appears only for $\bar J|\delta|$ larger than the spin--orbit splitting of the band~\cite{rezouali2026}, i.e.\ 20--40\,meV in most TMDs, which a proximity coupling of a few meV cannot reach (supplementary Figure~S1a). What the exciton sees of an AFM skyrmion is therefore decided by the staggered part, and in particular by whether $\mathbf Q$ connects the two valleys.

\section{Incommensurate interfaces: the exciton barely notices}
\begin{figure}[tbp]
\centering
\includegraphics[width=0.9\textwidth]{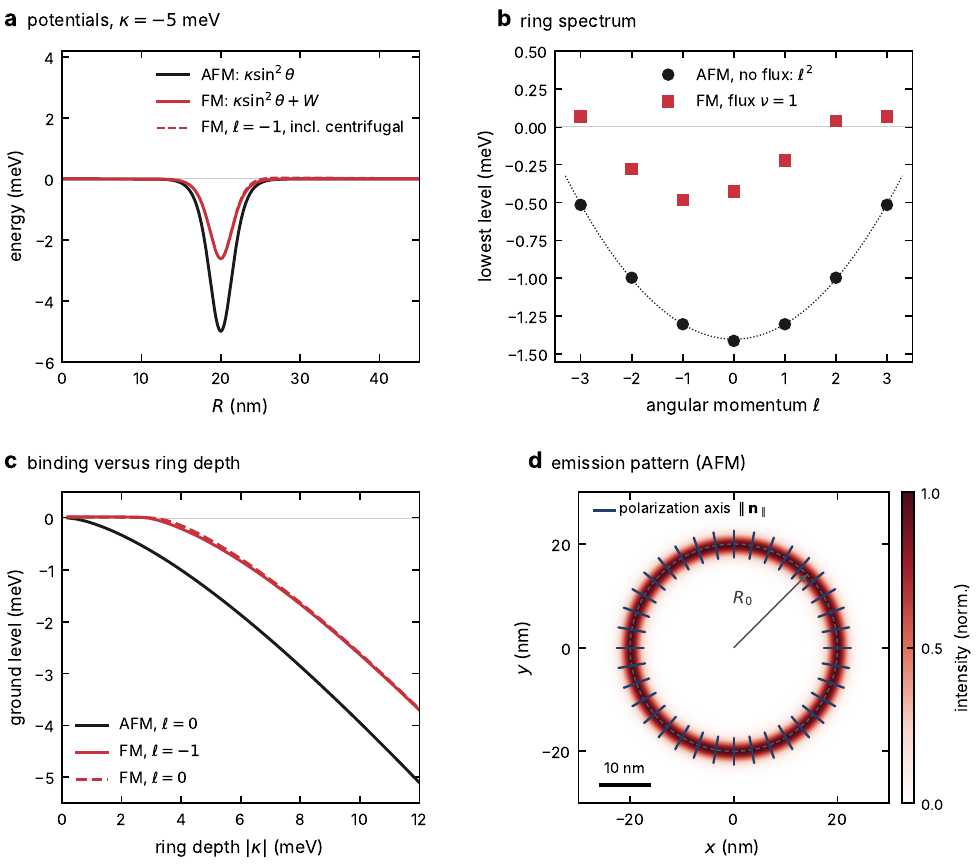}
\caption{Incommensurate interface compared with an FM skyrmion ($R_0=20$\,nm, $w=2$\,nm, $M=1.01\,m_0$). To make the comparison visible, the ring depth $\kappa=-5$\,meV is about 20 times larger than our estimate for a real incommensurate interface, and the wall is as narrow as for the FM skyrmions of ref~\cite{rezouali2026}. (a) Ring potential $\kappa\sin^2\theta$ of the AFM skyrmion and, for the FM skyrmion, the same ring plus the quantum-metric barrier $W$. (b) Lowest level for each angular momentum $\ell$: integer rotor (AFM) and approximately half-integer rotor (FM), whose levels $\ell=0$ and $\ell=-1$ are only nearly degenerate. (c) Ground level versus $|\kappa|$: binding without threshold (AFM) and with threshold (FM). (d) Emission pattern of the AFM ring state (colour: normalized intensity; dashed circle: $R_0$). The bars show the local polarization axis, which follows the in-plane N\'eel director (radial for a N\'eel skyrmion).}
\label{fig:incomm}
\end{figure}

If $\mathbf K+\mathbf Q$ lies far from the band edges, the staggered field acts only at second order, through intermediate states at an energy $E_{\mathbf Q}$ of order 1\,eV. Projected onto the Ising-locked spin states, it produces a scalar potential localized in the skyrmion wall (Methods),
\begin{equation}
V(\mathbf r)=\kappa\sin^2\theta(\mathbf r),\qquad \kappa=-\sigma\sum_{\mathbf Q}\frac{|J_{\mathbf Q}|^2\lambda_{\mathbf Q}}{2E_{\mathbf Q}^2}.
\label{eq:kappa}
\end{equation}
Since the spin does not follow the texture, the exciton feels neither an emergent flux nor the repulsive quantum-metric barrier that forms in the wall of an FM skyrmion~\cite{rezouali2026}. The AFM skyrmion acts as a flux-free ring with an ordinary integer rotor spectrum, $E_\ell\propto\ell^2$, and any $\kappa<0$ binds (Figure~\ref{fig:incomm}). The ring is, however, very shallow. For realistic proximity parameters equation~(\ref{eq:kappa}) gives $|\kappa|\lesssim0.25$\,meV, which binds only the lowest state, by about 15\,$\mu$eV (Methods). At an incommensurate interface the AFM skyrmion is thus practically invisible to the exciton. Figure~\ref{fig:incomm} uses a much deeper ring, $\kappa=-5$\,meV, only to make the qualitative differences from the FM case visible.

\section{Commensurate interfaces: valley mixing traps the exciton}
The picture changes once a wave vector of the AFM order connects the two valleys, $\mathbf Q=\mathbf K'-\mathbf K$. This happens, for example, when the magnetic unit cell is a $\sqrt3\times\sqrt3$ supercell of the semiconductor cell, three times larger and rotated by $30^\circ$. The staggered field then acts at first order, and it couples the two states of each Kramers pair of the semiconductor, i.e.\ the two states related by time reversal. For the pair $\{|K{\uparrow}\rangle,|K'{\downarrow}\rangle\}$ we obtain
\begin{equation}
H_{\rm Kr}=\frac{J_{\mathbf Q}}{2}\sin\theta\,\big[\cos(\phi_n+\chi)\,\varrho_x+\sin(\phi_n+\chi)\,\varrho_y\big],
\label{eq:Kr}
\end{equation}
where the Pauli matrices $\varrho$ act on the two members of the pair, $\phi_n$ is the azimuth of $\n$ and $\chi$ a constant phase fixed by the registry. In the other pair, $\{|K{\downarrow}\rangle,|K'{\uparrow}\rangle\}$, the field winds in the opposite sense. First-order valley mixing requires that the two sublattices occupy inequivalent registries with respect to the semiconductor (Methods).

The factor $\sin\theta$ tells us where the coupling acts: it vanishes in the skyrmion core and in the uniform N\'eel state, and is largest in the wall, where $\n$ lies in the plane. The lower eigenvalue of equation~(\ref{eq:Kr}), $-\tfrac{J_{\mathbf Q}}{2}\sin\theta$, is therefore a ring-shaped potential well on the wall. In contrast to the incommensurate case, its depth is linear in $J_{\mathbf Q}$ rather than suppressed by $J_{\mathbf Q}\lambda_{\mathbf Q}/E_{\mathbf Q}^2$.

To see how deep the ring really is, we have to include the second Kramers pair, which the pair model treats only perturbatively. The full four-state problem, $H=\lambda_c\tau_z\sigma_z+\tfrac{J_{\mathbf Q}}{2}(\n\cdot\bs)\tau_x$, conserves a generalized angular momentum and reduces to four coupled radial equations. Far from the skyrmion, where $n_z$ already mixes the valleys, the band edge lies at $-\sqrt{\lambda_c^2+J_{\mathbf Q}^2/4}$; in the wall it lies at $-\lambda_c-J_{\mathbf Q}/2$. The local depth of the well is therefore
\begin{equation}
V_{\rm ring}=\sqrt{\lambda_c^2+J_{\mathbf Q}^2/4}-\lambda_c-\frac{J_{\mathbf Q}}{2},
\label{eq:Vring}
\end{equation}
which tends to $-J_{\mathbf Q}/2$ for $\lambda_c\gg J_{\mathbf Q}$ and to $-\lambda_c$ for $\lambda_c\ll J_{\mathbf Q}$. The ring thus needs the Ising splitting: without it the coupling is invariant under spin rotations and the band edge no longer depends on the direction of $\n$. For a valley mixing of proximity strength, $J_{\mathbf Q}=3.5$\,meV, and a wall width $w=6$\,nm, the ring binds the exciton by 0.95\,meV at $\lambda_c=18$\,meV, and still by 0.4\,meV for the smallest conduction-band splittings found in TMDs (Figure~\ref{fig:comm}c)~\cite{kormanyos2015}. For the interlayer excitons of representative TMD heterobilayers we obtain bindings of 0.37--0.98\,meV and rotor spacings of 0.2--0.3\,meV (supplementary Table~S7). A commensurate AFM skyrmion is therefore a real trap for excitons, far deeper than its incommensurate counterpart.

\section{Half-integer angular momentum}
The trap is only half of the story. The off-diagonal element of equation~(\ref{eq:Kr}) contains the factor $e^{i\phi_n}$, and for a skyrmion of vorticity $\nu$ the in-plane N\'eel vector rotates as $\phi_n=\nu\phi+\chi$, where $\phi$ is the azimuth around the skyrmion centre ($\nu=1$ for an ordinary skyrmion). Every time the coupling moves the carrier from $K$ to $K'$, it therefore adds $\nu$ units of angular momentum. An eigenstate of the ring must then have the form
\begin{equation}
\Psi=\begin{pmatrix}a(R)\,e^{i\ell\phi}\\ b(R)\,e^{i(\ell+\nu)\phi}\end{pmatrix},
\end{equation}
with angular momentum $\ell$ in the $K$ component and $\ell+\nu$ in the $K'$ component. In the ring ground state the two components carry nearly equal weight (0.53 and 0.47 for the reference texture), so the rotational energy is the average of the two, $[\ell^2+(\ell+\nu)^2]/2=(\ell+\nu/2)^2+\nu^2/4$. Apart from a constant, the ring states thus form a half-integer rotor,
\begin{equation}
E_\ell=E_0+\frac{\hbar^2(\ell+\nu/2)^2}{2MR_0^2},
\label{eq:rotor}
\end{equation}
in which $\ell$ and $-\ell-\nu$ are degenerate. For $\nu=1$ the ground state is a doublet, $\ell=0$ and $\ell=-1$: one member has no winding in $K$ and one winding in $K'$, the other is its mirror image (Figure~\ref{fig:halfflux}). Here we used that, in an interlayer exciton~\cite{rivera2018}, only the electron sits in the layer in contact with the magnet, so its angular momentum is that of the exciton centre of mass, with mass $M$. In an intralayer exciton, electron and hole would both acquire the extra angular momentum, and the two contributions cancel.

\begin{figure}[tbp]
\centering
\includegraphics[width=\textwidth]{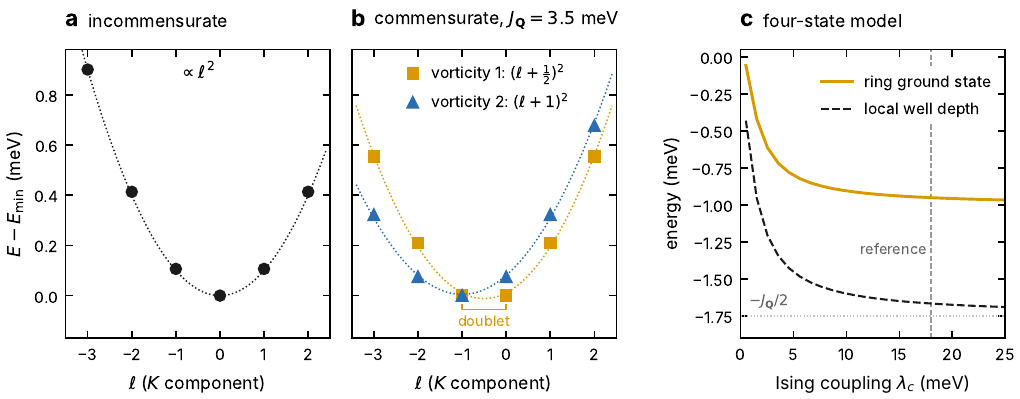}
\caption{Commensurate interface. (a) Reference: integer rotor of the incommensurate ring ($\kappa=-5$\,meV, $w=6$\,nm). (b) Exact ring spectra for $J_{\mathbf Q}=3.5$\,meV and $w=6$\,nm: half-integer rotor for vorticity 1, with the degenerate ground doublet $\ell=-1,0$, and integer rotor for vorticity 2. Dotted lines in (a) and (b): parabolic fits. (c) Four-state model: energy of the ring ground state and local well depth (equation~(\ref{eq:Vring})) versus the Ising coupling $\lambda_c$ (half the conduction-band splitting); dotted line: $-J_{\mathbf Q}/2$, the limit of the well depth for $\lambda_c\gg J_{\mathbf Q}$; dashed line: reference value $\lambda_c=18$\,meV. $R_0=20$\,nm, $M=1.01\,m_0$.}
\label{fig:comm}
\end{figure}

\begin{figure}[tbp]
\centering
\includegraphics[width=\textwidth]{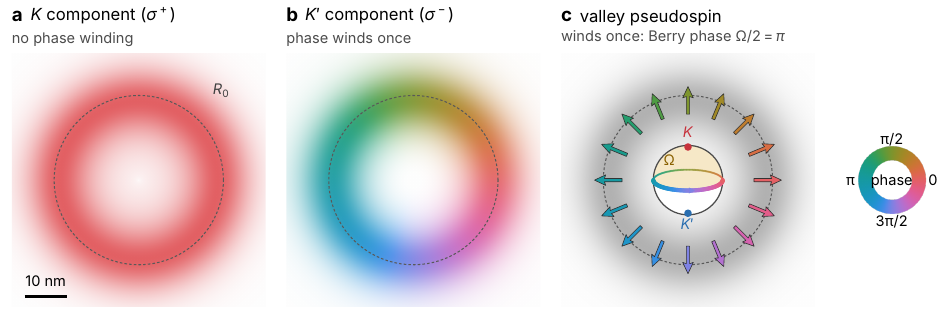}
\caption{The ring ground state in real space (doublet member $\ell=0$; $J_{\mathbf Q}=3.5$\,meV, $R_0=20$\,nm, $w=6$\,nm; dashed circle: $R_0$). (a) $K$ component, probed in $\sigma^+$, and (b) $K'$ component, probed in $\sigma^-$; hue: phase, saturation: density. The $K'$ component winds once more than the $K$ component. (c) Valley pseudospin along the ring (grey: density). The relative phase of the two components (arrows) winds once, so the pseudospin runs around the equator of the valley Bloch sphere (inset) and acquires the Berry phase $\Omega/2=\pi$. The two components carry weights of 0.53 and 0.47. The partner state $\ell=-1$ is the mirror image, with windings $-1$ ($K$) and $0$ ($K'$).}
\label{fig:halfflux}
\end{figure}

Equation~(\ref{eq:rotor}) is confirmed by exact numerical solutions of the coupled radial equations, which do not rely on any adiabatic approximation (Figure~\ref{fig:comm}b). Two control calculations show that the doublets indeed come from the valley mixing and not from the ring geometry. The incommensurate ring, with the same geometry but without valley mixing, gives an integer rotor without doublets (Figure~\ref{fig:comm}a). A texture with vorticity $\nu=2$, with the same valley mixing, also gives an integer rotor, because $\ell+\nu/2$ is then again an integer (Figure~\ref{fig:comm}b). Doublets require both valley mixing and an odd vorticity, which skyrmions and antiskyrmions have. N\'eel and Bloch skyrmions differ only in $\chi$ and give identical spectra.

The same result can be phrased in the language of geometric phases. Seen as a pseudospin, the exciton follows the in-plane field of equation~(\ref{eq:Kr}) around the equator of the valley Bloch sphere (Figure~\ref{fig:halfflux}c). After one turn it has enclosed half of the sphere and acquired the Berry phase~\cite{berry1984} $\pi$, so that the wavefunction changes sign, as for a particle circling half a flux quantum~\cite{aharonov1959}. This is the mechanism known from textured mesoscopic rings~\cite{loss1990} and from topological-insulator nanowires, whose surface electrons acquire a Berry phase $\pi$ and half-integer angular momentum~\cite{bardarson2010,zhang2010}.

It is instructive to compare this with an FM skyrmion, where a ring on the wall also collects a phase close to $\pi$ (Figure~\ref{fig:incomm}b). The two phases have a different origin. In the FM case, provided the exchange exceeds the spin--orbit splitting, the carrier spin follows the magnetization and the exciton moves in a genuine emergent magnetic field, spread over the whole skyrmion and carrying one flux quantum in total. A ring on the wall encloses about half of it, but the enclosed fraction depends on the radius of the loop. Ring states of finite width average it over the wall, so the levels $\ell=0$ and $-1$ are only nearly degenerate; for the texture of Figure~\ref{fig:incomm}b they differ by about 50\,$\mu$eV, a quarter of the rotor spacing. In the commensurate AFM case the emergent field is absent: the valley pseudospin stays in the equatorial plane for every $\theta$, so its Berry curvature vanishes wherever the exciton moves. The phase $\pi$ is a pure winding around the core, as for an Aharonov--Bohm phase without a magnetic field along the path. It does not depend on where the ring sits, and the degeneracy is exact. The spectrum remains a half-integer rotor for all $\lambda_c$ in the four-state model.


\section{How robust are the doublets?}
The degeneracy of $\ell$ and $-\ell-\nu$ is not an accident of the circular geometry. Two operations leave the pair Hamiltonian invariant for any in-plane pseudospin field: complex conjugation combined with an exchange of the two valley components, and, for odd $\nu$, a rotation by $\pi$ combined with $\varrho_z$. The two anticommute, and their product is an antiunitary operation that squares to $-1$. As for Kramers pairs of spin-$\frac12$ particles, all levels are then doubly degenerate. Any deformation of the skyrmion that keeps a twofold axis therefore leaves the doublets exactly degenerate. This includes the elliptical shapes that AFM skyrmions typically adopt~\cite{aldarawsheh2024}, as well as the Lorentz contraction of a moving AFM skyrmion. We have checked three perturbations that a real interface brings along (supplementary material). An elliptical deformation leaves the doublet degenerate even for an ellipticity of 0.2, whereas a combined elliptical and threefold deformation (amplitude 0.1 each), which has no rotation axis, splits it by about 60\,$\mu$eV. A residual sublattice imbalance adds a term $\tfrac{\bar J\delta}{2}\cos\theta\,\varrho_z$, which tilts the pseudospin out of the plane in the core and outside the skyrmion but not at the wall, where the exciton lives; even $\bar J\delta=10$\,meV splits the doublet by only 15\,$\mu$eV for $J_{\mathbf Q}=20$\,meV. Finally, the lattice potential of the magnet also mixes the valleys, $V_{\mathbf Q}\tau_x$, but it couples the lower Kramers pair only to the upper one, $2\lambda_c$ higher; for $|V_{\mathbf Q}|\le6$\,meV it splits the doublets by less than 30\,$\mu$eV.

\begin{figure}[tbp]
\centering
\includegraphics[width=\textwidth]{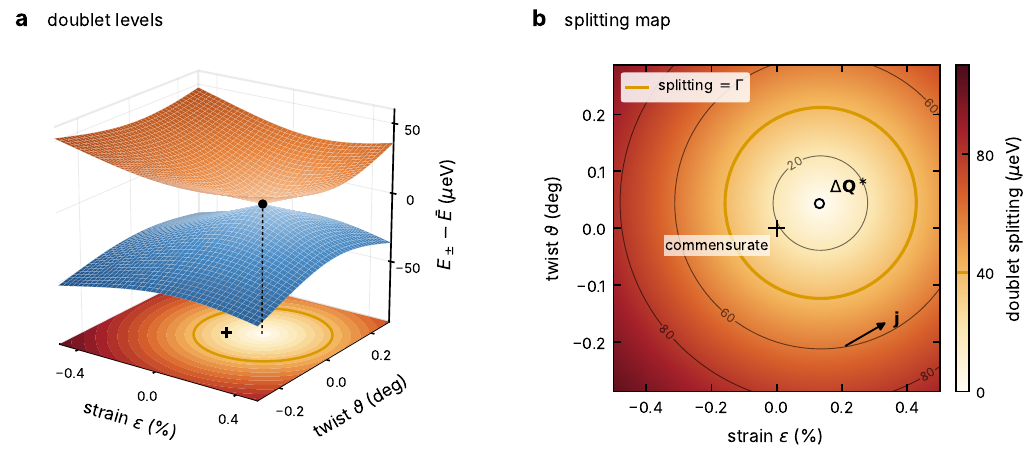}
\caption{Conical intersection of the ground doublet in the plane of strain $\epsilon$ and twist $\vartheta$, $\Delta\mathbf Q=|\mathbf K|(\epsilon,\vartheta)$. Exact two-dimensional calculations on a $21\times21$ grid ($J_{\mathbf Q}=3.5$\,meV, $R_0=20$\,nm, $w=6$\,nm, $|\mathbf K|=11.9$\,nm$^{-1}$) with a momentum-dependent valley mixing, $\xi_J=0.3$\,nm, whose gradient $\mathbf j=\nabla_{\mathbf q}|J(\mathbf q)|$ points at $30^\circ$ (arrow). (a) The two doublet levels relative to their mean $\bar E$, which shifts quadratically with the mismatch. They touch in a single point; the floor shows the splitting map of (b), with commensurability marked by a cross. (b) Doublet splitting. The degeneracy is shifted from commensurability (cross) to $\Delta\mathbf Q^\ast$ (circle), parallel to $\mathbf j$. Gold line: splitting equal to the linewidth $\Gamma=40\,\mu$eV, a circle of radius 0.30\% in $\Delta\mathbf Q$ around $\Delta\mathbf Q^\ast$; thin lines: 20, 60 and 80\,$\mu$eV. Both axes use the same scale in $\Delta\mathbf Q$; 1\% of strain corresponds to $0.57^\circ$ of twist.}
\label{fig:cone}
\end{figure}

The real enemy of the doublets is an imperfect registry. A lattice mismatch $\epsilon$ or a twist shifts the valley mixing by $\Delta\mathbf Q$ and multiplies it by a phase $e^{i\Delta\mathbf Q\cdot\mathbf r}$. The two observables react on very different scales (supplementary Figure~S1). The ring itself is robust: its binding stays near 1\,meV up to $\epsilon\approx1\%$ and halves only at $\epsilon\approx2.6\%$. The doublets are fragile: the phase gradient couples their two members at first order and splits them by about $\hbar^2|\Delta\mathbf Q|/4MR_0$, independently of $J_{\mathbf Q}$. Two further couplings of the same form, which arise from the momentum dependence of $J(\mathbf q)$ and from remote bands, move the point of exact degeneracy away from perfect commensurability to a material-dependent $\Delta\mathbf Q^\ast$, by $|\Delta\mathbf Q^\ast|/|\mathbf K|\approx0.35\%\times(\xi_J/0.1\,\mathrm{nm})(J_{\mathbf Q}/20\,\mathrm{meV})$, where $\xi_J=|\nabla_{\mathbf q}\ln J(\mathbf q)|$ at $\mathbf Q$ (supplementary material). Computed on a grid of strain and twist, the two doublet levels form a cone whose apex lies at $\Delta\mathbf Q^\ast$ (Figure~\ref{fig:cone}). Around the apex the splitting grows linearly, by about 13\,$\mu$eV per 0.1\%. Keeping the doublet splitting below a 40\,$\mu$eV linewidth therefore requires the effective mismatch to stay within 0.3\% of $|\mathbf K|$, i.e.\ a twist below about $0.2^\circ$. Turned around, this sensitivity is itself a prediction: tuning strain or twist through $\Delta\mathbf Q^\ast$ should close the doublet linearly.

\section{Optical signature}
\begin{figure}[tbp]
\centering
\includegraphics[width=0.85\textwidth]{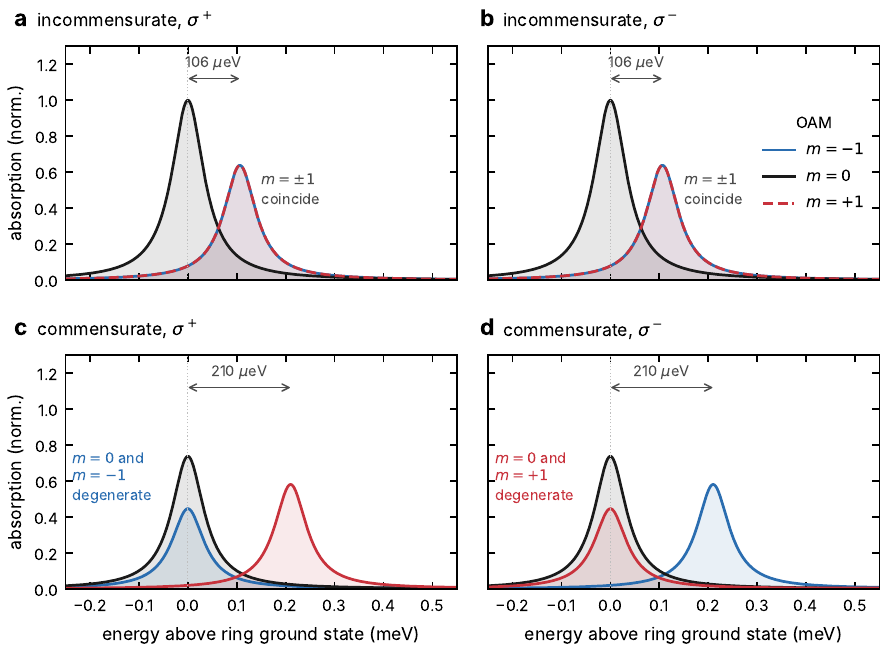}
\caption{Spin- and OAM-resolved absorption of the ring states for OAM $m=-1,0,+1$ (spot radius 25\,nm, linewidth 40\,$\mu$eV, $R_0=20$\,nm, $w=6$\,nm). (a,b) Incommensurate interface ($\kappa=-5$\,meV for visibility), where $m=\pm1$ coincide (dashed $m=+1$ on top of $m=-1$). (c,d) Commensurate interface with $J_{\mathbf Q}=3.5$\,meV, where $m=-1$ ($\sigma^+$) or $m=+1$ ($\sigma^-$) is degenerate with $m=0$. Arrows give the spacing to the next rotor level.}
\label{fig:optics}
\end{figure}

The doublets can be read out with light that carries OAM $m$~\cite{allen1992}. For an interlayer exciton, $\sigma^+$ light probes the $K$ component of a ring state and $\sigma^-$ light its $K'$ component. Combining the two selection rules, circular polarization and OAM, gives direct access to the angular momenta of Figure~\ref{fig:halfflux}. Figure~\ref{fig:optics} shows the absorption for a spot of 25\,nm radius centred on the skyrmion, which requires near-field excitation. At an incommensurate interface both polarizations show the same pattern: $m=0$ at the ground level and $m=\pm1$ together one rotor quantum higher. At a commensurate interface, the ground doublet has angular momentum 0 in one valley and $-1$ in the other (or vice versa). In $\sigma^+$, therefore, one of $m=\pm1$ is degenerate with $m=0$ while the other lies 0.2\,meV higher, and in $\sigma^-$ the pattern is mirrored. Which of $m=\pm1$ joins $m=0$ depends on the sign of the vorticity and on the spin of the lower Kramers pair; Figure~\ref{fig:optics} shows the case $m=-1$.

The fingerprint of a commensurate AFM skyrmion is thus an OAM dichroism within each circular polarization, with $(\sigma^\pm,m)$ and $(\sigma^\mp,-m)$ at the same energy. An FM skyrmion behaves differently: its uniform exchange splits the valleys, so the $\sigma^+$ and $\sigma^-$ patterns are shifted in energy rather than mirrored. A single spin- and OAM-resolved absorption measurement can therefore tell an FM from a compensated AFM skyrmion, and an incommensurate from a commensurate interface. For intralayer excitons, where the angular momenta of electron and hole cancel, a symmetry-allowed coupling of the bright exciton to the in-plane N\'eel director pins the polarization axis to the azimuth of $\n$, and the ring emits a cylindrical vector beam~\cite{zhan2009} (Figure~\ref{fig:incomm}d).

\section{What an experiment requires}
Table~\ref{tab:design} collects the conditions a heterostructure must meet. They fall into three groups: the interface must provide first-order valley mixing, the skyrmion must have the right size, and the spectroscopy must resolve sub-meV levels.

\emph{The interface.} The antiferromagnet must be compensated and its order must have a staggered component at $\mathbf K'-\mathbf K$, which requires its two sublattices to occupy inequivalent registries, as for N\'eel order on a honeycomb lattice in a $\sqrt3\times\sqrt3$ registry. Orders in which the two spin directions are related by a lattice translation, such as zigzag or stripe order, lack this component and give only the shallow ring of the incommensurate case. The magnet must be an insulator, since a metal would screen the exciton, and it must be in direct contact with the semiconductor: a component of the exchange with in-plane momentum $|\mathbf K|$ decays as $e^{-|\mathbf K|d}$ with the distance $d$, so every additional atomic layer of about 0.3\,nm reduces $J_{\mathbf Q}$ by more than an order of magnitude. Finally, the electron layer should have a large conduction-band splitting, $|\lambda_c|\gg J_{\mathbf Q}$, so that the ring depth approaches $J_{\mathbf Q}/2$.
A candidate is MnPS$_3$ on MoTe$_2$. MnPS$_3$ is a layered antiferromagnetic insulator in which each Mn moment is antiparallel to its three neighbours in the honeycomb layer and points nearly perpendicular to it~\cite{ressouche2010}. Its in-plane lattice constant at room temperature, 6.077\,\AA~\cite{ouvrard1985}, lies within 0.3\% of $\sqrt3\,a_{\rm MoTe_2}=6.095$\,\AA~\cite{puotinen1961}, so that the two lattices nearly fit a $\sqrt3\times\sqrt3$ registry, and MoTe$_2$ is also the Mo-based electron layer with the largest conduction-band splitting (supplementary Table~S7). The remaining mismatch is comparable to the tolerance derived above, so that strain or twist may be needed to bring the interface to the point of degeneracy. Whether the match holds at low temperature, where neutron diffraction gives 6.05(1)\,\AA\ for MnPS$_3$ at 90\,K~\cite{ressouche2010}, and how large $J_{\mathbf Q}$ is at this interface remain to be determined.

\begin{figure}[tbp]
\centering
\includegraphics[width=\textwidth]{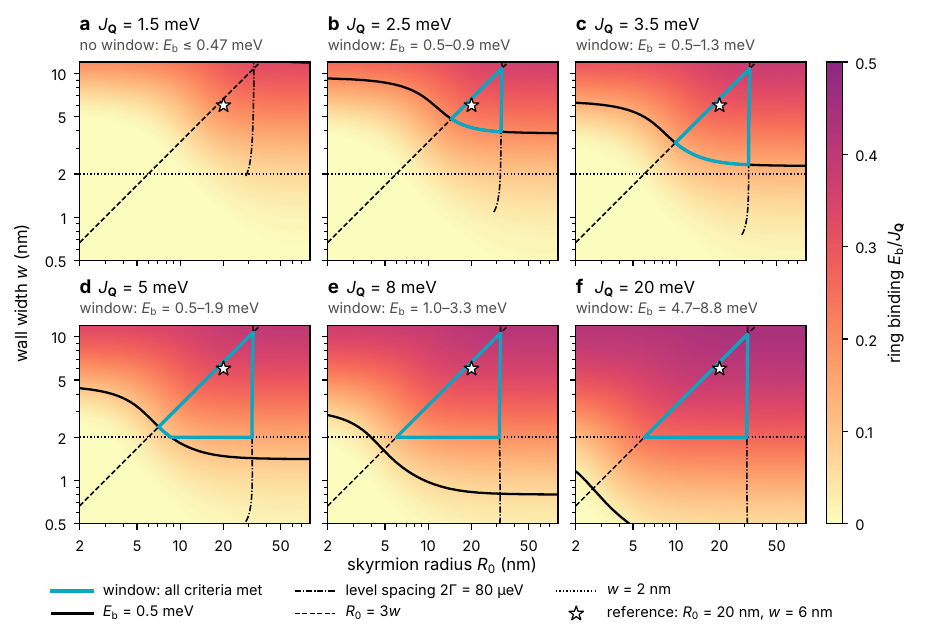}
\caption{Design window as a function of skyrmion radius $R_0$ and wall width $w$, for six values of the valley mixing $J_{\mathbf Q}$. Colour: exact binding of the ring ground state in units of $J_{\mathbf Q}$ (pair model, $\lambda_c\gg J_{\mathbf Q}$, $M=1.01\,m_0$). Cyan outline: window in which all criteria are met; the second line above each panel gives the range of binding inside it. Solid line: binding of 0.5\,meV, above which the exciton is bound by more than about $6k_BT$ at 1\,K. Dash-dotted line: next ring level $2\Gamma=80\,\mu$eV above the ground doublet; to its right the rotor levels cannot be resolved. The line ends where the ring loses its second level. Dashed line: $R_0=3w$; dotted line: $w=2$\,nm. The mismatch criterion (splitting below $\Gamma=40\,\mu$eV for an effective mismatch of 0.1\% of $|\mathbf K|=11.9$\,nm$^{-1}$) is met everywhere in the window. Star: reference texture of Figures~\ref{fig:comm}--\ref{fig:optics}. (a) For $J_{\mathbf Q}=1.5$\,meV no window exists. (b)--(f) The window opens above $J_{\mathbf Q}\approx1.7$\,meV and grows towards small $R_0$ and $w$ with increasing $J_{\mathbf Q}$, while its upper bounds stay fixed.}
\label{fig:window}
\end{figure}

\begin{figure}[tbp]
\centering
\includegraphics[width=\textwidth]{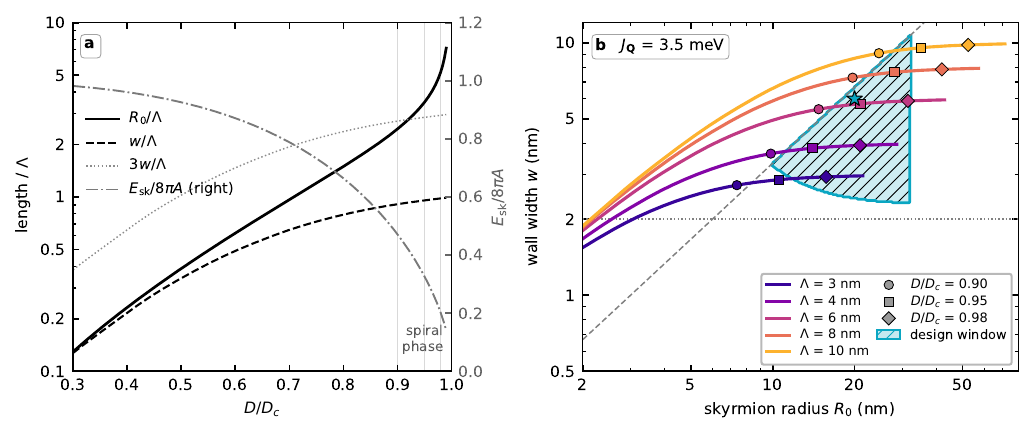}
\caption{AFM skyrmions of a uniaxial antiferromagnet with interfacial DMI compared with the design window. (a) Universal profile (continuum model, no field): radius $R_0$, wall width $w$ and $3w$ in units of $\Lambda=\sqrt{A/K_u}$, and skyrmion energy above the N\'eel state in units of $8\pi A$ (right axis), as a function of $D/D_c$, with $D_c=4A/\pi\Lambda$. (b) The same skyrmions for $\Lambda=3$, 4, 6, 8 and 10\,nm on top of the design window of Figure~\ref{fig:window}c ($J_{\mathbf Q}=3.5$\,meV, $\Gamma=40\,\mu$eV). Symbols mark $D/D_c=0.90$, 0.95 and 0.98; star: reference texture. All curves enter the window for $D/D_c\approx0.92$--0.99.}
\label{fig:afm}
\end{figure}

\emph{The skyrmion.} Figure~\ref{fig:window} combines the criteria into a design window in the plane of skyrmion radius $R_0$ and wall width $w$: a ring bound by at least 0.5\,meV, separated from the core ($R_0\ge3w$) and wider than the exciton, a next rotor level well above the linewidth, and a doublet that stays unresolved for an effective mismatch of 0.1\%. The upper bounds of the window are purely kinematic and do not depend on $J_{\mathbf Q}$: the rotor spacing limits the radius to $R_0\lesssim32$\,nm, and the separation of ring and core limits the wall to $w\lesssim R_0/3$. The valley mixing sets only the lower bounds. Since the binding never exceeds about $0.3\,J_{\mathbf Q}$ within these geometric limits, no window exists below $J_{\mathbf Q}\approx1.7$\,meV. For $J_{\mathbf Q}=3.5$\,meV the window covers radii of 10--32\,nm and walls of 2.5--10\,nm, and it contains the reference texture used throughout this paper. To connect these numbers with the magnet, we describe a uniaxial antiferromagnet by its stiffness $A$, its anisotropy $K_u$ and an interfacial Dzyaloshinskii--Moriya interaction (DMI) $D$ (Methods). All lengths then scale with $\Lambda=\sqrt{A/K_u}=c/\omega_0$, the ratio of spin-wave velocity and spin-wave gap, which sets the wall width, while the radius depends only on $D/D_c$, with $D_c=4A/\pi\Lambda$ the DMI at which the N\'eel state gives way to a spiral (Figure~\ref{fig:afm}). Skyrmions fall into the window for $\Lambda\approx3$--10\,nm and $D/D_c\approx0.92$--0.99. If the antiferromagnet is itself centrosymmetric, the interfacial DMI must come from the broken inversion symmetry at the contact with the semiconductor, which the heterostructure provides by construction. Such an interfacial DMI has been observed in a van der Waals ferromagnet: covering Fe$_3$GeTe$_2$ with WTe$_2$ induces $|D|\approx1.0$\,mJ\,m$^{-2}$, estimated from the change of the domain width~\cite{wu2020}. For comparison, $A=1$\,pJ\,m$^{-1}$ and $\Lambda=3$--10\,nm give $D_c=0.13$--0.42\,mJ\,m$^{-2}$. A TMD can thus induce an interfacial DMI of the required size or larger. Because this DMI acts only at the contact, its effective value decreases with the thickness of the magnet, which offers a way to bring $D/D_c$ into the narrow window. For MnPS$_3$/MoTe$_2$, $D$ remains to be computed. Such skyrmions are metastable, with energies of $(0.14$--$0.42)\times8\pi A$ above the N\'eel state, and become soft against elliptical deformations close to $D_c$, which, as shown above, keep the doublets degenerate.

\emph{The spectroscopy.} The most serious hurdle is the linewidth. Resolving the rotor levels requires full linewidths of about 0.1\,meV, whereas free interlayer excitons in hBN-encapsulated samples still show 5--10\,meV and localized ones 0.2--1\,meV (supplementary Table~S7). Their lifetimes of nanoseconds and longer show, however, that the intrinsic limit lies far lower. Broader lines shrink the window only from the side of large skyrmions, since $R_0^{\max}\propto\Gamma^{-1/2}$. A distribution of skyrmion sizes is less harmful than one might expect: in each skyrmion one OAM channel stays locked to $m=0$ independently of $R_0$, and for a 20\% spread of radii the far-field ring line broadens only from 80 to 110\,$\mu$eV. The far field, however, probes only $m=0$; the OAM contrast requires a near-field spot centred on an individual skyrmion. The OAM-resolved absorption needs no thermal population, whereas trapping excitons in the ring requires the binding to win over the entropy of free motion, which for one skyrmion per $\mu$m$^2$ limits the temperature to about 2\,K (supplementary material).

A further obstacle is specific to interlayer excitons. In TMD heterobilayers they are trapped by the moir\'e potential of the bilayer itself~\cite{seyler2019,mahdikhanysarvejahany2021}, which in twisted or lattice-mismatched stacks is far deeper than the rings considered here. The proposal therefore requires an aligned and nearly lattice-matched heterobilayer, in which this moir\'e potential is weak or its period much larger than the skyrmion.
A long moir\'e period alone, however, is not sufficient. Because the two members of a doublet differ by one unit of angular momentum, a smooth potential with gradient $F$ across the skyrmion couples them at first order and splits them by about $FR_0$ (1.0--1.2\,$FR_0$ in the pair model for $R_0=10$--30\,nm). For $R_0=20$\,nm and $\Gamma=40\,\mu$eV, the potential must therefore change by less than about 2\,$\mu$eV per nanometre across the skyrmion. A moir\'e potential of depth $V_{\rm M}$ and period $L_{\rm M}$ has gradients of order $\pi V_{\rm M}/L_{\rm M}$, about 30\,$\mu$eV\,nm$^{-1}$ even for $V_{\rm M}=10$\,meV and $L_{\rm M}=1\,\mu$m. The proposal therefore relies on atomic reconstruction. At twist angles below about $1^\circ$, TMD heterobilayers relax into domains of uniform, commensurate stacking, separated by walls 2--5\,nm wide; near $60^\circ$ the domains are hexagonal and reach about 100\,nm~\cite{weston2020,rosenberger2020}. In MoSe$_2$/WSe$_2$, extended domains of a single registry show the interlayer excitons of that registry~\cite{zhao2023}. Inside a domain the moir\'e potential is absent, so that the criterion becomes: each skyrmion, including its ring of radius $R_0+w$, must lie inside a single reconstructed domain, a few wall widths away from its edges. For $R_0=20$\,nm this calls for H-stacked domains of about 100\,nm.

If these conditions are met, the bound exciton should also survive the motion of the skyrmion. Stripping it off would require accelerations of order $E_b/Mw\sim10^{16}$\,m\,s$^{-2}$, far beyond those of current-driven skyrmions, so a moving AFM skyrmion would carry its exciton along the current, as discussed for FM skyrmions in ref~\cite{rezouali2026} (supplementary material).

\begin{table}[tbp]\centering\small
\caption{Conditions for observing the doublets ($R_0=20$\,nm unless stated).}
\label{tab:design}
\begin{tabular}{>{\raggedright\arraybackslash}p{0.18\linewidth}>{\raggedright\arraybackslash}p{0.37\linewidth}>{\raggedright\arraybackslash}p{0.35\linewidth}}\hline
Quantity & Requirement & Reason\\\hline
Magnetic order & compensated, sublattices with inequivalent registries (e.g.\ N\'eel) & staggered component at $\mathbf K'-\mathbf K$\\
Registry & commensurate, e.g.\ $\sqrt3\times\sqrt3$ & first-order valley mixing\\
Magnet & insulating, in direct contact & short-ranged proximity exchange; no quenching\\
Compensation & $\bar J|\delta|<\Delta_c$ & otherwise FM-like emergent flux\\
Effective mismatch & $\lesssim0.3\%$ of $|\mathbf K|$ (twist $\lesssim0.2^\circ$) & doublet splitting below a 40\,$\mu$eV linewidth\\
Vorticity & odd & half-integer rotor\\
Valley mixing & $J_{\mathbf Q}\gtrsim2$\,meV & ring binding $\ge0.5$\,meV (Figure~\ref{fig:window})\\
Skyrmion radius & $R_0\approx10$--30\,nm & $R_0\ge3w$; next ring level $\ge2\Gamma$ above the doublet\\
Wall width & $w\approx2.5$--10\,nm, $w\le R_0/3$ & wider than the exciton; deeper ring\\
Spin stiffness and DMI & $\Lambda=c/\omega_0\approx3$--10\,nm, $D/D_c\approx0.92$--0.99 & sets $w$ and $R_0$ (Figure~\ref{fig:afm})\\
Exciton & interlayer, electron at the magnet, $|\lambda_c|\gg J_{\mathbf Q}$ & single coupled carrier; ring depth $\approx J_{\mathbf Q}/2$ (Table~S7)\\
Heterobilayer & aligned, nearly lattice-matched & weak moir\'e potential\\
Spectroscopy & full linewidth $\lesssim0.1$\,meV, $T\lesssim1$\,K & rotor spacing $\approx0.2$\,meV\\
Excitation & near-field spot centred on a skyrmion & the far field probes only $m=0$\\\hline
\end{tabular}
\end{table}

\section{Conclusions}
AFM skyrmions can trap interlayer excitons, but only at commensurate interfaces. Whether an exciton notices the texture is decided by the registry of the interface rather than by the strength of the exchange. At an incommensurate interface, all couplings odd in the N\'eel vector average out and only a very shallow ring remains. At a commensurate interface, the staggered exchange mixes the two valleys of the semiconductor at first order and turns the skyrmion wall into a trap about 1\,meV deep. Because the mixing transfers angular momentum between the valleys, the trapped excitons rotate with half-integer angular momentum. The resulting doublets are protected by any twofold axis of the texture, and they show up optically as an OAM dichroism in which $\sigma^+$ and $\sigma^-$ mirror each other, in contrast to the shifted patterns of an FM skyrmion. Equivalently, the exciton acquires a Berry phase $\pi$ per turn, which here is fixed by symmetry rather than by the geometry of the texture.

The requirements are demanding: a compensated insulator in direct and commensurate contact with the semiconductor, an effective mismatch below 0.3\%, a weak moir\'e potential, skyrmions of 10--30\,nm radius, and linewidths of about 0.1\,meV. The main open quantity is the valley mixing $J_{\mathbf Q}$ itself. First-principles calculations of commensurate antiferromagnet/semiconductor interfaces can supply it, and the design map then shows directly whether a given combination can display the doublets. Beyond single skyrmions, a periodic array of compensated skyrmions would realize a lattice in which excitons pick up a phase $\pi$ around every skyrmion, with protected band touchings and, for suitable geometries, Aharonov--Bohm caging.

\section{Methods}
\emph{Symmetry of the uniform and staggered couplings.} For a texture that varies slowly on the lattice scale, the exchange field of equation~(\ref{eq:H}) separates into the uniform part $\bar J\delta\,\n(\mathbf r)$ and staggered parts at those magnetic reciprocal vectors $\mathbf Q$ at which the structure factors of the two sublattices have opposite sign. Each factor of $\n$ in the low-energy Hamiltonian comes with either $\bar J\delta$ or a $J_{\mathbf Q}$. A staggered insertion transfers a momentum $\mathbf Q$, and a process that starts and ends at the same band edge must transfer zero momentum in total. For sublattices related by a translation $\mathbf t_{\rm m}$ of the magnetic layer, as in row-wise or checkerboard order, every staggered $\mathbf Q$ obeys $e^{i\mathbf Q\cdot\mathbf t_{\rm m}}=-1$, so an odd number of staggered insertions cannot add up to zero momentum. Unless $\mathbf Q$ connects the valleys, staggered insertions therefore occur only in pairs, and every term odd in $\n$ carries a factor $\delta$. Conversely, first-order valley mixing is forbidden if the two sublattices are related by a translation $\mathbf t$ of the semiconductor lattice. In that case the staggered field obeys $\mathbf b(\mathbf r+\mathbf t)=-\mathbf b(\mathbf r)$, whereas $e^{i(\mathbf K'-\mathbf K)\cdot\mathbf t}$ is always a cube root of unity, so the component at $\mathbf K'-\mathbf K$ must vanish.

\emph{Skyrmion profiles.} We use rotationally symmetric textures $\theta(R)=\pi+\mathrm{gd}[(R+R_0)/w]+\mathrm{gd}[(R-R_0)/w]$, with $\mathrm{gd}(x)=\arcsin\tanh x$, radius $R_0$ and wall parameter $w$, and $\phi_n=\nu\phi+\chi$ for vorticity $\nu$. Deformed textures are treated in the supplementary material.

\emph{Incommensurate ring.} With the identity $(\n\cdot\bs)\sigma_z(\n\cdot\bs)=2n_z\,\n\cdot\bs-\sigma_z$ and a spin splitting $\lambda_{\mathbf Q}$ of the intermediate states, a Schrieffer--Wolff transformation projected onto the Ising-locked spin states gives equation~(\ref{eq:kappa}). For a circular texture and a threefold-symmetric set of $\mathbf Q$, the levels $\pm\ell$ are degenerate (supplementary material). For $|J_{\mathbf Q}|\lesssim50$\,meV, $\lambda_{\mathbf Q}\lesssim50$\,meV and $E_{\mathbf Q}\sim0.5$\,eV, we obtain $|\kappa|\lesssim0.25$\,meV, which binds only the $\ell=0$ state, by about 15\,$\mu$eV for $w=4$\,nm. Any $\kappa<0$ binds, with $E_b\simeq-2Mw^2\kappa^2/\hbar^2$ for small $|\kappa|$, whereas an FM ring binds only above $|\kappa|=\hbar^2/(8Mw^2)$.

\emph{Ring spectra.} The centre-of-mass Hamiltonians (the scalar ring of equation~(\ref{eq:kappa}), the Kramers pair of equation~(\ref{eq:Kr}), and the four-state model including $\lambda_c$ and the structural valley mixing) conserve a generalized angular momentum and reduce to coupled radial equations. Written for $u(R)=\sqrt R\,\psi(R)$, these are discretized by finite differences on a uniform grid (spacing 0.04--0.05\,nm, $R_{\rm max}=120$\,nm), and the lowest eigenvalues are obtained by shift-invert Lanczos diagonalization.

\emph{Mismatch.} A phase $e^{i\Delta\mathbf Q\cdot\mathbf r}$ breaks the rotational symmetry. We expand both components of the Kramers pair in angular harmonics $|\ell|\le L$ ($L=30$--60) on a radial grid ($N=420$, $R_{\rm max}=60$\,nm), evaluate the coupling blocks by a fast Fourier transform of their angular dependence and diagonalize the resulting sparse matrix in the same way.

\emph{Optics.} OAM-resolved absorption spectra follow from the overlaps of the ring states with Laguerre--Gauss spots $g_m(R)\propto(R/s)^{|m|}e^{-R^2/2s^2}e^{im\phi}$ ($s=25$\,nm), broadened by Lorentzians of half width at half maximum $\Gamma=40\,\mu$eV (full width $2\Gamma=80\,\mu$eV), which is what we call the linewidth throughout; $\sigma^+$ and $\sigma^-$ probe the $K$ and $K'$ components.

\emph{Continuum AFM skyrmions.} The N\'eel vector $\mathbf n$ is described by $E=\int d^2r\,[A(\nabla\mathbf n)^2+K_u(1-n_z^2)+D\,(n_z\nabla\!\cdot\!\mathbf n-\mathbf n\!\cdot\!\nabla n_z)]$. The compensated texture has no stray field, and interlayer exchange is absent for a single magnetic layer at the interface. In units of $\Lambda=\sqrt{A/K_u}$ the energy depends only on $D/D_c$. We obtained the radial profile $\theta(r)$ by direct minimization of the energy on a nonuniform radial grid; as for the model profiles, $R_0$ is the radius at which $\theta=\pi/2$ and $w$ the inverse slope there.

\emph{Design window.} For each $J_{\mathbf Q}$, binding and level spacing were computed exactly for the pair model on a logarithmic grid of 41 radii (2--80\,nm) and 35 wall widths (0.5--12\,nm), with a radial spacing of at most 0.04\,nm and $R_{\rm max}\ge120$\,nm, and interpolated by bicubic splines in $(\ln R_0,\ln w)$ to locate the boundaries of the window.

\emph{Parameters.} Unless stated otherwise, we use $M=1.01\,m_0$, $\lambda_c=18$\,meV, $J_{\mathbf Q}=3.5$\,meV, $R_0=20$\,nm, $w=6$\,nm and $|\mathbf K|=11.9$\,nm$^{-1}$, representative of an interlayer exciton in a TMD heterobilayer ($|\mathbf K|$ corresponds to a lattice constant of 0.352\,nm).

\section*{Supplementary material}
The supplementary material contains: derivation of the parity rule and of equation~(\ref{eq:kappa}); Kramers-pair Hamiltonian; analytic ring results; four-state model; detuning estimate and regime map; effective mismatch and gradient corrections; robustness against sublattice imbalance; symmetry protection of the doublets; structural valley mixing; deformed skyrmions; design window, linewidth and size dispersion; interlayer excitons of representative heterobilayers; exciton form factor; temperature; Thiele dynamics with a bound exciton; numerical methods (PDF).

\section*{Data availability statement}
The data and the Python codes that support the findings of this study will be openly available following publication in Zenodo at https://doi.org/10.5281/zenodo.25395107.

\section*{Acknowledgements}
Funding has been provided by the Priority Programme SPP 2137 ``Skyrmionics'' (Project LO 1659/8-1) of the Deutsche Forschungsgemeinschaft (DFG). We also acknowledge funding through Project No.~328545488 -- CRC/TRR 227, Project No.~B12, and by the German Excellence Strategy -- EXC 3112/1 -- 533767171 (Center for Chiral Electronics). K.R. acknowledges funding from the Open Research Fund of the General Direction of Research and Technological Development (DGRSDT) of the Ministry of Higher Education and Scientific Research, Algeria. The authors disclose the use of AI tools to assist with drafting and refining portions of the manuscript based on author-provided scientific ideas and context that were critically reviewed, verified and revised.

\bibliographystyle{unsrtnat}
\bibliography{afm_refs}



\section*{Supplementary material}

# Supplementary material for “Antiferromagnetic skyrmions trap interlayer excitons at commensurate van der Waals interfaces”


Selcuk Sözeri[1,2†], Karim Rezouali[2,3††], and Samir Lounis[1,*]

[1]Institute of Physics and Halle-Berlin-Regensburg Cluster of Excellence CCE, Martin-Luther-University Halle-Wittenberg, 06099 Halle (Saale), Germany
[2]Faculty of Physics and CENIDE, University of Duisburg-Essen, D-47053 Duisburg, Germany
[3]Laboratoire de Physique Théorique, Faculté des Sciences Exactes, Université de Bejaia, 06000 Bejaia, Algeria
[†]selcuk.soezeri@physik.uni-halle.de
[††]karim.rezouali@univ-bejaia.dz
[*]samir.lounis@physik.uni-halle.de
Corresponding author: Selcuk Sözeri


## Contents



# S1 Model

We consider a carrier in the two-dimensional semiconductor with valley index $\tau = \pm 1$, spin $\mathbf{s} = \boldsymbol{\sigma}/2$ and Ising spin–orbit coupling $\lambda_c$, which splits the two spin states in each valley by $2\lambda_c$. The carrier couples to the localized moments of an antiferromagnetic (AFM) interface layer,

$$H = \varepsilon(\mathbf{p}) + \lambda_c \tau \sigma_z + \sum_j J(\mathbf{r} - \mathbf{R}_j)\, \eta_j\, \mathbf{n}(\mathbf{R}_j) \cdot \mathbf{s}, \qquad \eta_j = \begin{cases} +1, & j \in \mathrm{A} \\ -1, & j \in \mathrm{B}. \end{cases} \tag{S1}$$

Here $\mathbf{n}(\mathbf{r})$ is the slowly varying Néel vector with $|\mathbf{n}| = 1$, and canting is neglected. We describe the skyrmion by the $360^\circ$ profile

$$\theta(R) = \pi + \mathrm{gd}\Big(\frac{R + R_0}{w}\Big) + \mathrm{gd}\Big(\frac{R - R_0}{w}\Big), \qquad \mathrm{gd}(x) = \arcsin \tanh x, \tag{S2}$$

with radius $R_0$ and wall width $w$, and $\mathbf{n} = (\sin\theta \cos\phi_n, \sin\theta \sin\phi_n, \cos\theta)$, where $\phi_n = \nu\phi + \chi$ for vorticity $\nu$ and helicity $\chi$.

**Fourier decomposition.** For a texture that varies slowly on the lattice scale, the exchange field seen by the carrier is

$$\mathbf{b}(\mathbf{r}) = \bar{J}\delta\, \mathbf{n}(\mathbf{r}) + \sum_{\mathbf{Q} \in \mathcal{M}} J_{\mathbf{Q}}\, e^{i\mathbf{Q}\cdot\mathbf{r}}\, \mathbf{n}(\mathbf{r}), \qquad \delta = \frac{J_{\mathrm{A}} - J_{\mathrm{B}}}{J_{\mathrm{A}} + J_{\mathrm{B}}}. \tag{S3}$$

Here $J_{\mathrm{A,B}}$ are the couplings of the two sublattices to the carrier at $q \to 0$, weighted by the form factor of the semiconductor states and summed over the registries realized at the interface, and $\bar{J} \propto J_{\mathrm{A}} + J_{\mathrm{B}}$. The set $\mathcal{M}$ contains the magnetic reciprocal vectors at which the structure factors of A and B have opposite sign. We first consider collinear order in which B follows from A by a translation $\mathbf{t}_{\mathrm{m}}$ of the magnetic layer, as for row-wise, stripe and checkerboard order. The structure factors of A and B are then either equal or opposite at every reciprocal vector: $e^{i\mathbf{Q}\cdot\mathbf{t}_{\mathrm{m}}} = -1$ for all $\mathbf{Q} \in \mathcal{M}$, whereas $e^{i\mathbf{G}\cdot\mathbf{t}_{\mathrm{m}}} = 1$ on the reciprocal lattice $\mathcal{G}_{\mathrm{m}}$ of the chemical lattice of the layer. The uniform part also has components at $\mathbf{G} \in \mathcal{G}_{\mathrm{m}}$ with $\mathbf{G} \neq 0$, which are proportional to the difference of the A and B couplings. We omit them in eq S3 because they do not act at first order; at a commensurate interface, those that coincide with reciprocal vectors of the semiconductor simply add to $\bar{J}\delta$. In the slowly varying limit, only those $\mathbf{Q}$ that connect band edges (modulo reciprocal vectors $\mathbf{G}$ of the semiconductor) act at first order.

# S2 Parity rule and the role of registry

**Parity rule.** Each insertion of $\mathbf{b}$ is linear in $\mathbf{n}$, so a term of the low-energy Hamiltonian with $k$ factors of $\mathbf{n}$ arises at order $k$. A uniform insertion transfers a momentum in $\mathcal{G}_{\mathrm{m}}$ and is proportional to the difference of the A and B couplings, whereas a staggered insertion transfers a momentum in $\mathcal{M}$. A process that starts and ends at the same band edge must transfer zero momentum modulo the reciprocal lattice of the semiconductor; at an incommensurate interface this means zero momentum. If the process contains an odd number of staggered insertions, its total momentum $\mathbf{q}$ obeys $e^{i\mathbf{q}\cdot\mathbf{t}_{\mathrm{m}}} = -1$ and therefore cannot vanish. Staggered insertions thus occur in even numbers, as in $|J_{\mathbf{Q}}|^2$, and a term odd in $\mathbf{n}$ contains at least one uniform insertion, so it vanishes for $\delta = 0$. The skyrmion number $Q_{\mathrm{sk}} = \frac{1}{4\pi} \int \mathbf{n} \cdot (\partial_x \mathbf{n} \times \partial_y \mathbf{n})\, d^2r$ and the emergent vector potential of the adiabatic FM theory are both odd in $\mathbf{n}$. The integer emergent flux of FM skyrmions therefore enters only through the imbalance. Terms even in $\mathbf{n}$, i.e. functions of the director $\mathbf{n} \otimes \mathbf{n}$, survive at $\delta = 0$. Note that the rule does not follow from the substitution $\mathbf{n} \to -\mathbf{n}$ alone, which reverses the staggered part as well; it rests on the momentum bookkeeping.

**Exceptions.**

- If a vector of $\mathcal{M}$ coincides with $\mathbf{K}' - \mathbf{K}$ modulo the semiconductor reciprocal lattice (commensurate interface), a single staggered insertion connects the valleys. This valley-mixing term is odd in $\mathbf{n}$ but proportional to $J_{\mathbf{Q}}$ rather than to $\delta$; it is the subject of Sections S6–S9.

- If A and B are related only by a point operation, as for Néel order on a honeycomb lattice, the structure factors at $\mathbf{G} \neq 0$ are neither equal nor opposite, and three Fourier components of the first star can add up to zero momentum. The resulting third-order terms are of order $|J_{\mathbf{G}}|^3/E_{\mathbf{G}}^2 \approx 0.03\,\mathrm{meV}$ for $|J_{\mathbf{G}}| = 20\,\mathrm{meV}$ and $E_{\mathbf{G}} = 0.5\,\mathrm{eV}$. They act as a small effective imbalance, far below the threshold of eq S4.

**When does $\delta$ vanish?** $\delta = 0$ requires that the sublattices A and B couple equally to the carrier.

- At an *incommensurate* interface, the sites of each sublattice sample all registries with respect to the semiconductor uniformly. For sublattices related by $\mathbf{t}_{\mathrm{m}}$, which are structurally equivalent, $\delta$ then averages to zero up to corrections that scale with the inverse coherence area; the same holds for the uniform components at $\mathbf{G} \neq 0$.

- At a *commensurate* interface, $\delta$ is fixed by the registries of the A and B sites and is in general nonzero. It vanishes by symmetry only if an operation of the semiconductor lattice interchanges A and B.

**Proposition (translation forbids valley mixing).** If A and B are related by a lattice translation $\mathbf{t}$ of the semiconductor, the exchange field has no component that couples the valleys.

*Proof.* The assumption implies $\mathbf{b}(\mathbf{r}+\mathbf{t}) = -\mathbf{b}(\mathbf{r})$ for a uniform $\mathbf{n}$. Writing $\mathbf{b}(\mathbf{r}) = \sum_{\mathbf{q}} \mathbf{b}_{\mathbf{q}} e^{i\mathbf{q}\cdot\mathbf{r}}$, this requires $e^{i\mathbf{q}\cdot\mathbf{t}} = -1$ for every nonzero $\mathbf{b}_{\mathbf{q}}$. Valley mixing needs $\mathbf{q} = \mathbf{K}' - \mathbf{K} + \mathbf{G}$. Since $\mathbf{G}\cdot\mathbf{t} \in 2\pi\mathbb{Z}$ and $\mathbf{K}' - \mathbf{K} = -2\mathbf{K}$ with $3\mathbf{K}\cdot\mathbf{t} \in 2\pi\mathbb{Z}$, one has $e^{i\mathbf{q}\cdot\mathbf{t}} \in \{1, e^{2\pi i/3}, e^{-2\pi i/3}\}$, which is never $-1$. Hence $\mathbf{b}_{\mathbf{K}'-\mathbf{K}+\mathbf{G}} = 0$. $\square$

**Consequence.** First-order valley mixing (Sections S6–S9) therefore requires sublattices with inequivalent registries. A residual imbalance $\delta \neq 0$ is then generic; we quantify its effect in Section S9.

# S3 Uncompensated part: the integer flux

At first order, only the uniform part acts on the band-edge states of a single valley. This is the FM problem of ref 1 with $J \to \bar{J}\delta$. The emergent flux is switched on once the exchange exceeds the relevant splitting $\Delta$, which is $|\Delta_{BD}|/2$ for intralayer excitons and the conduction-band splitting $\Delta_c = 2\lambda_c$ for a single carrier:

$$\bar{J}|\delta| > \Delta. \tag{S4}$$

For a single carrier, the uniform exchange enters as $\frac{\bar{J}\delta}{2}\,\mathbf{n}\cdot\boldsymbol{\sigma}$. The effective field $\left(\frac{\bar{J}\delta}{2}n_x, \frac{\bar{J}\delta}{2}n_y, \lambda_c + \frac{\bar{J}\delta}{2}n_z\right)$ then covers the whole sphere, and the carrier spin can follow the texture, only if $\bar{J}|\delta| > 2\lambda_c = \Delta_c$. Below this threshold the carrier spin stays locked to the Ising axis, and the uniform part only contributes a valley Zeeman shift $\propto \bar{J}\delta n_z$.

# S4 Incommensurate interface: second-order ring

If $\mathbf{K}+\mathbf{Q}$ lies far from the band edges, at an energy $E_{\mathbf{Q}}$ of the order of $1\,\mathrm{eV}$, and the intermediate states carry a spin splitting $\lambda_{\mathbf{Q}}\sigma_z$, second-order (Schrieffer–Wolff) perturbation theory gives

$$H^{(2)} = -\sum_{\mathbf{Q}} \frac{|J_{\mathbf{Q}}|^2}{4}\,(\mathbf{n}\cdot\boldsymbol{\sigma})\left(E_{\mathbf{Q}} + \lambda_{\mathbf{Q}}\sigma_z\right)^{-1}(\mathbf{n}\cdot\boldsymbol{\sigma}). \tag{S5}$$

Expanding to first order in $\lambda_{\mathbf{Q}}/E_{\mathbf{Q}}$ and using the identities

$$(\mathbf{n}\cdot\boldsymbol{\sigma})^2 = 1, \qquad (\mathbf{n}\cdot\boldsymbol{\sigma})\,\sigma_z\,(\mathbf{n}\cdot\boldsymbol{\sigma}) = 2n_z\,\mathbf{n}\cdot\boldsymbol{\sigma} - \sigma_z, \tag{S6}$$

we obtain

$$H^{(2)} = \text{const} + \sum_{\mathbf{Q}} \frac{|J_{\mathbf{Q}}|^2\lambda_{\mathbf{Q}}}{4E_{\mathbf{Q}}^2}\,\bigl(2n_z\,\mathbf{n}\cdot\boldsymbol{\sigma} - \sigma_z\bigr). \tag{S7}$$

The second identity follows from $(\mathbf{a}\cdot\boldsymbol{\sigma})(\mathbf{b}\cdot\boldsymbol{\sigma}) = \mathbf{a}\cdot\mathbf{b} + i\boldsymbol{\sigma}\cdot(\mathbf{a}\times\mathbf{b})$: one has $(\mathbf{n}\cdot\boldsymbol{\sigma})\sigma_z = n_z + i\boldsymbol{\sigma}\cdot(\mathbf{n}\times\hat{z})$ and $[\,n_z + i\boldsymbol{\sigma}\cdot(\mathbf{n}\times\hat{z})](\mathbf{n}\cdot\boldsymbol{\sigma}) = n_z\,\mathbf{n}\cdot\boldsymbol{\sigma} - \boldsymbol{\sigma}\cdot[(\mathbf{n}\times\hat{z})\times\mathbf{n}] = 2n_z\,\mathbf{n}\cdot\boldsymbol{\sigma} - \sigma_z$. As required by the parity rule, eq S7 is even in $\mathbf{n}$.

**Projection.** Since $\lambda_c \gg |J_{\mathbf{Q}}|^2\lambda_{\mathbf{Q}}/E_{\mathbf{Q}}^2$, the spin remains locked to $\sigma_z = \sigma$, and only the diagonal part of eq S7 survives, $\mathbf{n}\cdot\boldsymbol{\sigma} \to n_z\sigma$. With $2n_z^2 - 1 = 1 - 2\sin^2\theta$ this gives the scalar potential

$$V(\mathbf{r}) = \kappa\sin^2\theta(\mathbf{r}), \qquad \kappa = -\sigma\sum_{\mathbf{Q}} \frac{|J_{\mathbf{Q}}|^2\lambda_{\mathbf{Q}}}{2E_{\mathbf{Q}}^2}. \tag{S8}$$

Since the eigenvector does not depend on $\mathbf{n}$, there is no Berry connection at this order, hence no emergent flux and no quantum-metric potential. For $|J_{\mathbf{Q}}| = 50\,\text{meV}$, $\lambda_{\mathbf{Q}} = 50\,\text{meV}$ and $E_{\mathbf{Q}} = 0.5\,\text{eV}$ we find $|\kappa| \approx 0.25\,\text{meV}$, and for $|J_{\mathbf{Q}}| = 10\,\text{meV}$ only $|\kappa| \approx 0.01\,\text{meV}$. For an exciton, the electron and hole contributions combine to $\kappa_X = \kappa_c - \kappa_v$. For $|\kappa_X| \leq 0.25\,\text{meV}$ and $R_0 = 20\,\text{nm}$, the ring binds only the $\ell = 0$ state, by 1 and $15\,\mu\text{eV}$ for $w = 2$ and $4\,\text{nm}$, respectively. The larger value $\kappa = -5\,\text{meV}$ used in Figures 2, 3a and 6 of the main text merely illustrates the flux-free rotor.

**Gradient correction.** The energies of the intermediate states depend on the carrier momentum, $E_{\mathbf{Q}}(\mathbf{p}) \simeq E_{\mathbf{Q}} + \mathbf{v}_{\mathbf{Q}}\cdot\mathbf{p}$, with $\mathbf{v}_{\mathbf{Q}}$ their group velocity. Expanding the denominator to first order and using $(\mathbf{n}\cdot\boldsymbol{\sigma})(\mathbf{v}\cdot\mathbf{p})(\mathbf{n}\cdot\boldsymbol{\sigma}) = \mathbf{v}\cdot\mathbf{p} + \hbar\,\boldsymbol{\sigma}\cdot[\mathbf{n}\times(\mathbf{v}\cdot\nabla)\mathbf{n}]$, which follows from $\mathbf{n}\cdot\partial\mathbf{n} = 0$, gives, apart from a constant shift of the band minimum,

$$\delta H^{(2)} = \hbar\,\boldsymbol{\sigma}\cdot\bigl[\mathbf{n}\times(\mathbf{u}\cdot\nabla)\mathbf{n}\bigr] \;\to\; \hbar\sigma\sin^2\theta\,(\mathbf{u}\cdot\nabla)\phi_n, \qquad \mathbf{u} = \sum_{\mathbf{Q}} \frac{|J_{\mathbf{Q}}|^2\,\mathbf{v}_{\mathbf{Q}}}{4E_{\mathbf{Q}}^2}, \tag{S9}$$

where the arrow denotes the projection onto $\sigma_z = \sigma$. The term is even in $\mathbf{n}$, acts as a scalar on a locked spin and carries no flux. It vanishes for a threefold-symmetric set of $\mathbf{Q}$, but not for single-$\mathbf{Q}$ (row-wise) order. With $\hbar u/|\kappa| = \hbar v_{\mathbf{Q}}/2\lambda_{\mathbf{Q}}$, it modulates the ring potential around the skyrmion with a relative amplitude $\hbar v_{\mathbf{Q}}/(2\lambda_{\mathbf{Q}}R_0) \approx 0.15$ for $\hbar v_{\mathbf{Q}} = 0.3\,\text{eV nm}$, $\lambda_{\mathbf{Q}} = 50\,\text{meV}$ and $R_0 = 20\,\text{nm}$. Like an elliptical distortion, this dipolar modulation splits the levels $\pm\ell$ at second order, by $12\,\mu\text{eV}$ for $\kappa = -1\,\text{meV}$ and $\hbar u = 3\,\text{meV nm}$, and by 0.14–0.26 meV for the illustrative $\kappa = -5\,\text{meV}$ with $\hbar u = 7.5$–$15\,\text{meV nm}$ (`gradient_term.py`). For realistic $|\kappa|$ only $\ell = 0$ is bound, and the term plays no role. At a commensurate interface the same term enters the Kramers pair; we discuss it in Section S8.

## S5 Exciton centre of mass and analytic ring results

For an exciton with Bohr radius $a_B \ll w$, the centre-of-mass Hamiltonian is

$$H_X = \frac{(\mathbf{P} - \hbar\,\delta_{\text{eff}}\mathbf{a})^2}{2M} + \delta_{\text{eff}}^2 W(\mathbf{R}) + \kappa_X\sin^2\theta(\mathbf{R}), \tag{S10}$$

with $\delta_{\text{eff}} = 1$ if the flux is switched on according to eq S4 (FM limit) and $\delta_{\text{eff}} = 0$ otherwise. Here $\mathbf{a}$ and $W = \frac{\hbar^2}{8M}[(\nabla\theta)^2 + \nu^2\sin^2\theta/R^2]$ are the emergent vector potential and the quantum-metric potential of the FM theory,[1] with $a_\phi = \frac{\nu}{2R}(\cos\theta - 1)$.

Near the wall, $x = R - R_0$, eq S2 gives $\sin^2\theta \simeq \text{sech}^2(x/w)$ and $\theta' \simeq \text{sech}(x/w)/w$, hence

$$\int dx\,\sin^2\theta = 2w, \qquad \int dx\,W \simeq \frac{\hbar^2}{8M}\int dx\,\theta'^2 = \frac{\hbar^2}{4Mw}. \tag{S11}$$

**(i) AFM binding.** If the decay length $\xi = \hbar/\sqrt{2M|E_b|}$ is small compared with $R_0$, the ring acts as a shallow one-dimensional well, and

$$E_b \simeq -\frac{M}{2\hbar^2}\Big(\int dx\, V\Big)^2 = -\frac{2Mw^2\kappa_X^2}{\hbar^2} \qquad (\kappa_X < 0), \tag{S12}$$

without any threshold. For $\xi \gtrsim R_0$ the ring behaves like a two-dimensional well, and the binding becomes exponentially weak.

**(ii) FM threshold.** With the barrier $W$, binding requires $\int (V + W)\, dx < 0$, i.e.

$$|\kappa_X| > \frac{\hbar^2}{8Mw^2}, \tag{S13}$$

a lower bound that the centrifugal and Aharonov–Bohm terms raise further.

**(iii) Ring spectra.** For $R_0 \gg w$,

$$E_\ell^{\mathrm{AFM}} = E_0 + \frac{\hbar^2\ell^2}{2MR_0^2}, \qquad E_\ell^{\mathrm{FM}} = E_0 + \frac{\hbar^2(\ell + \nu/2)^2}{2MR_0^2}, \tag{S14}$$

because $a_\phi R_0 = -\nu/2$ at the wall: the FM ring encloses half of the skyrmion's flux quantum. This flux belongs to a genuine emergent magnetic field, $\propto \mathbf{n} \cdot (\partial_x \mathbf{n} \times \partial_y \mathbf{n})$, which is spread over the whole skyrmion; a loop of radius $R$ encloses the fraction $[1 - \cos\theta(R)]/2$ of it, which equals $\frac{1}{2}$ only at $\theta = \pi/2$. Ring states of finite width average this fraction over the wall, so the levels $\ell$ and $-\ell - \nu$ are only nearly degenerate. The commensurate AFM case of Section S6 differs in this respect: there is no emergent field at the wall, and the degeneracy is exact. For $R_0 = 20\,\mathrm{nm}$, $\kappa_X = -5\,\mathrm{meV}$ and $w = 2\,\mathrm{nm}$ ($6\,\mathrm{nm}$), $\ell = 0$ and $\ell = -1$ differ by $54\,\mu\mathrm{eV}$ ($21\,\mu\mathrm{eV}$), compared with a rotor spacing of about $0.21\,\mathrm{meV}$.

**Table S1.** Analytic limits compared with radial finite-difference solutions ($R_0 = 20\,\mathrm{nm}$, $M = 1.01\,m_0$, $\hbar^2/M = 75.4\,\mathrm{meV\,nm^2}$).

| quantity | parameters | numerical | analytic |
| --- | --- | --- | --- |
| AFM binding $E_b$ (meV) | $\kappa_X = -1\,\mathrm{meV}$, $w = 2\,\mathrm{nm}$ | $-0.093$ | $-0.106$ (eq S12) |
| | $\kappa_X = -2\,\mathrm{meV}$, $w = 2\,\mathrm{nm}$ | $-0.33$ | $-0.42$ |
| FM threshold $\lvert\kappa_X\rvert$ (meV) | $w = 1\,\mathrm{nm}$ | 10.5 | 9.4 (eq S13) |
| | $w = 2\,\mathrm{nm}$ | 2.9 | 2.4 |
| | $w = 4\,\mathrm{nm}$ | 0.89 | 0.59 |

# S6 Commensurate interface: Kramers-pair Hamiltonian

Let a magnetic reciprocal vector satisfy $\mathbf{Q} = \mathbf{K}' - \mathbf{K}$ (mod $\mathbf{G}$). The valley-mixing part of eq S3 is then

$$H_{\mathrm{mix}} = \frac{J_{\mathbf{Q}}}{2}\,(\mathbf{n} \cdot \boldsymbol{\sigma})\,\big(e^{i\chi_Q}\tau_+ + e^{-i\chi_Q}\tau_-\big), \tag{S15}$$

with a phase $\chi_Q$ fixed by the registry. With $H_0 = \lambda_c \tau_z \sigma_z$, the conduction states form two Kramers pairs, $\mathcal{P}_+ = \{|K{\uparrow}\rangle, |K'{\downarrow}\rangle\}$ at $+\lambda_c$ and $\mathcal{P}_- = \{|K{\downarrow}\rangle, |K'{\uparrow}\rangle\}$ at $-\lambda_c$. Using $\langle\uparrow|\mathbf{n}\cdot\boldsymbol{\sigma}|\downarrow\rangle = n_x - i n_y = \sin\theta\, e^{-i\phi_n}$ and $\langle\uparrow|\mathbf{n}\cdot\boldsymbol{\sigma}|\uparrow\rangle = n_z$, we find:

- within $\mathcal{P}_+$: $\langle K{\uparrow}|H_{\mathrm{mix}}|K'{\downarrow}\rangle = \frac{J_{\mathbf{Q}}}{2} \sin\theta\, e^{i(\chi_Q - \phi_n)}$;
- within $\mathcal{P}_-$: $\langle K{\downarrow}|H_{\mathrm{mix}}|K'{\uparrow}\rangle = \frac{J_{\mathbf{Q}}}{2} \sin\theta\, e^{i(\chi_Q + \phi_n)}$;
- between pairs: $\langle K{\uparrow}|H_{\mathrm{mix}}|K'{\uparrow}\rangle = \frac{J_{\mathbf{Q}}}{2} n_z e^{i\chi_Q}$, an energy $2\lambda_c$ away.

Within a pair, with pseudospin Pauli matrices $\varrho$ and $\chi = \chi_Q$ absorbed into $\phi_n$, this gives

$$H_{\mathrm{Kr}} = \frac{J_{\mathbf{Q}}}{2} \sin\theta \left[ \cos\phi_n \, \varrho_x + \sin\phi_n \, \varrho_y \right]. \tag{S16}$$

Eq S16 is written for $\mathcal{P}_+$. In $\mathcal{P}_-$ the field winds in the opposite sense, $\phi_n \to -\phi_n$, which amounts to $\nu \to -\nu$ in what follows and leaves the Berry phase and the level structure unchanged. The coupling between the pairs enters at second order as a scalar $\propto J_{\mathbf{Q}}^2 n_z^2/\lambda_c$; the four-state model of Section S7 includes it exactly.

**Angular momentum transfer.** Since $\phi_n = \nu\phi + \chi$, the off-diagonal element of eq S16 carries the factor $e^{\mp i\nu\phi}$: each transfer between $K$ and $K'$ changes the orbital angular momentum by $\nu$. The two components of an eigenstate therefore carry angular momenta $\ell$ and $\ell+\nu$, and in the ring, where both carry nearly equal weight, the rotational energy is $\propto [\ell^2 + (\ell+\nu)^2]/2 = (\ell+\nu/2)^2 + \nu^2/4$. This is the origin of the half-integer rotor; the exact equations below make it quantitative.

**Exact two-component equations.** We write the pair spinor as

$$\psi = \frac{1}{\sqrt{2\pi R}} \big( f(R)\, e^{i\ell\phi},\; g(R)\, e^{i(\ell+\nu)\phi} \big).$$

Together with the kinetic energy, eq S16 then gives

$$\begin{pmatrix} T_\ell & \frac{J_{\mathbf{Q}}}{2}\sin\theta \\ \frac{J_{\mathbf{Q}}}{2}\sin\theta & T_{\ell+\nu} \end{pmatrix} \begin{pmatrix} f \\ g \end{pmatrix} = E \begin{pmatrix} f \\ g \end{pmatrix}, \qquad T_m = -\frac{\hbar^2}{2M} \Big( \frac{d^2}{dR^2} - \frac{m^2 - 1/4}{R^2} \Big), \tag{S17}$$

which we solve without adiabatic approximation. The spectrum is invariant under $(\ell, f, g) \to (-\ell-\nu, g, f)$, since $T_\ell = T_{-\ell}$; this is the origin of the degenerate pairs $(\ell, -\ell-\nu)$. For $\nu = 1$, $J_{\mathbf{Q}} = 20\,\mathrm{meV}$, $R_0 = 20\,\mathrm{nm}$ and $w = 2$–$4\,\mathrm{nm}$, the levels follow $(\ell + \frac{1}{2})^2$ with spacings of 0.20 and 0.59 meV, and each ring state has equal weight on $K$ and $K'$ (Table S2). For $\nu = 2$ the spectrum is an integer rotor.

**Berry phase.** The same result follows in the adiabatic picture. The lower eigenstate of eq S16 is $|-\rangle = (1, -e^{i\phi_n})/\sqrt{2}$ in the pair basis, with energy $-\frac{J_{\mathbf{Q}}}{2}\sin\theta$. Its Berry connection along the azimuth is $A_\phi = i\langle -|\partial_\phi|-\rangle = -\frac{1}{2}\partial_\phi\phi_n = -\nu/2$, and a closed loop around the wall accumulates the Berry phase

$$\gamma = \oint A_\phi \, d\phi = -\nu\pi \equiv \nu\pi \pmod{2\pi}, \tag{S18}$$

which is $\pi$ for odd and 0 for even $\nu$; the same holds for the upper eigenstate. Because the pseudospin field stays in the equatorial plane, the corresponding Berry curvature vanishes wherever the field is finite. Unlike in the FM case, the exciton therefore moves in no emergent field: the phase $\pi$ stems from the winding of the pseudospin around the core, where $\sin\theta \to 0$, much as in the Aharonov–Bohm effect of an infinitely thin solenoid, and it does not depend on the radius of the loop. A pseudospin following an in-plane field that winds around a ring is the situation of textured mesoscopic rings[2] and of the surface states of topological-insulator nanowires.[3,4]

**Table S2.** Exact solutions of eq S17 ($\nu = 1$, $R_0 = 20\,\mathrm{nm}$, $M = 1.01\,m_0$).

| $J_{\mathbf{Q}}$, $w$ | ground level | degenerate pair | spacings | $K$ weight |
|---|---|---|---|---|
| 20 meV, 4 nm | −7.16 meV | $\ell = 0, -1$ | 0.20, 0.59 meV | 0.50 |
| 20 meV, 2 nm | −5.25 meV | $\ell = 0, -1$ | 0.20, 0.59 meV | 0.50 |
| 40 meV, 4 nm | −15.8 meV | $\ell = 0, -1$ | 0.20, 0.59 meV | 0.50 |

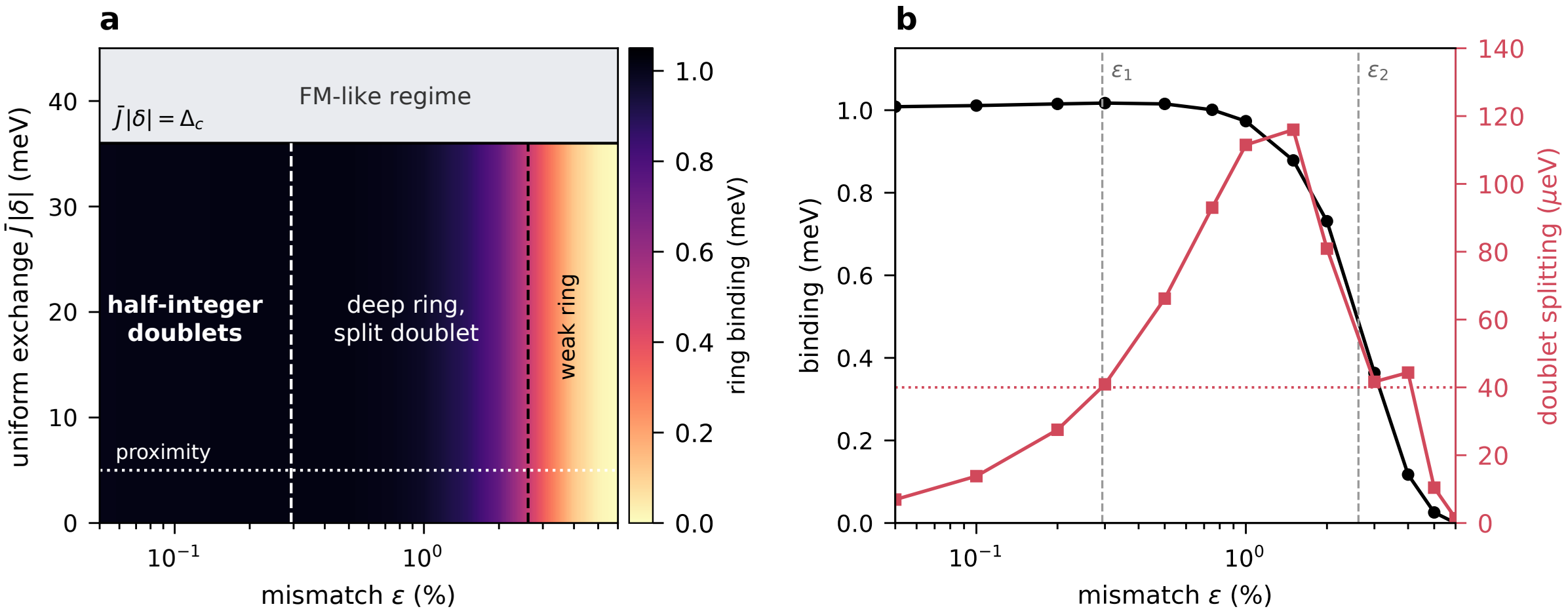


**Figure S1.** Regimes of an interlayer exciton at a commensurate interface. (a) Ring binding versus the uniform exchange $\bar{J}|\delta|$ left by the sublattice imbalance and versus the mismatch $\epsilon$, measured from the point of exact degeneracy $\Delta\mathbf{Q}^*$. Above $\bar{J}|\delta| = \Delta_c$ ($\Delta_c = 2\lambda_c = 36\,\text{meV}$ for $\lambda_c = 18\,\text{meV}$, solid line) the uniform exchange switches on the integer flux of the FM case (grey). Since $|\delta| \leq 1$, a coupling of proximity strength, $\bar{J} \lesssim 5\,\text{meV}$, stays below the dotted line and never reaches this threshold. Below the threshold, the colour shows the binding of the ring ground state from exact two-dimensional calculations of the pair model ($\lambda_c \gg J_{\mathbf{Q}}$, $J_{\mathbf{Q}} = 3.5\,\text{meV}$, $R_0 = 20\,\text{nm}$, $w = 6\,\text{nm}$, $|\mathbf{K}| = 11.9\,\text{nm}^{-1}$). White dashed line: the mismatch splits the ground doublet by more than a $40\,\mu\text{eV}$ linewidth ($\epsilon_1 = 0.29\%$); black dashed line: the binding has dropped to half ($\epsilon_2 = 2.6\%$). (b) Binding (black) and doublet splitting (red) versus $\epsilon$; dotted: $40\,\mu\text{eV}$.

## S7 Four-state model

In the space of both Kramers pairs, the full problem reads

$$H_4 = \lambda_c \tau_z \sigma_z + \frac{J_{\mathbf{Q}}}{2} (\mathbf{n} \cdot \boldsymbol{\sigma}) \tau_x. \tag{S19}$$

For $\nu = 1$ it conserves $j = \ell + s_z$, with angular momenta $j - \frac{1}{2}$ for the spin-up and $j + \frac{1}{2}$ for the spin-down components in both valleys. The radial couplings are $\pm\frac{J_{\mathbf{Q}}}{2} \cos\theta$ between $|K\sigma\rangle$ and $|K'\sigma\rangle$, and $\frac{J_{\mathbf{Q}}}{2} \sin\theta$ between $|K{\uparrow}\rangle$ and $|K'{\downarrow}\rangle$ as well as between $|K{\downarrow}\rangle$ and $|K'{\uparrow}\rangle$. The local band edges are

$$E_{\text{bg}} = -\sqrt{\lambda_c^2 + J_{\mathbf{Q}}^2/4} \quad (\mathbf{n} \parallel \hat{z}), \qquad E_{\text{wall}} = -\lambda_c - \frac{J_{\mathbf{Q}}}{2} \quad (\mathbf{n} \perp \hat{z}), \tag{S20}$$

since for $\mathbf{n} \parallel \hat{z}$ the coupling $n_z$ mixes states that are split by $2\lambda_c$, whereas for $\mathbf{n} \perp \hat{z}$ it mixes the degenerate partners of $\mathcal{P}_-$. The local well depth is therefore

$$V_{\text{ring}} = \sqrt{\lambda_c^2 + J_{\mathbf{Q}}^2/4} - \lambda_c - \frac{J_{\mathbf{Q}}}{2} \;\to\; \begin{cases} -J_{\mathbf{Q}}/2 + J_{\mathbf{Q}}^2/(8\lambda_c), & \lambda_c \gg J_{\mathbf{Q}}, \\ -\lambda_c, & \lambda_c \ll J_{\mathbf{Q}}. \end{cases} \tag{S21}$$

For $\lambda_c \to 0$ the coupling becomes invariant under spin rotations, and the ring disappears. The ring forms in the lower pair $\mathcal{P}_-$, and its depth is set by $\min(\lambda_c, J_{\mathbf{Q}}/2)$. Numerically, for $J_{\mathbf{Q}} = 20\,\text{meV}$ the ring ground state is bound by $3.8\,\text{meV}$ at $\lambda_c = 10\,\text{meV}$ and by $0.4\,\text{meV}$ at $\lambda_c = 1.5\,\text{meV}$, with $j = \pm\frac{1}{2}$ degenerate for all $\lambda_c$.

# S8 Detuning from commensurability

If $\mathbf{Q} = \mathbf{K}' - \mathbf{K} + \Delta\mathbf{Q}$, the valley-mixing element $\langle K|H|K'\rangle$, which picks out the Fourier component of the staggered field at $-\mathbf{Q}$, carries the phase $e^{-i\Delta\mathbf{Q}\cdot\mathbf{r}}$:

$$H_{\mathrm{Kr}} = \frac{J_{\mathbf{Q}}}{2} \sin\theta \begin{pmatrix} 0 & e^{-i\phi_n} e^{-i\Delta\mathbf{Q}\cdot\mathbf{r}} \\ \text{h.c.} & 0 \end{pmatrix}, \tag{S22}$$

with $|\Delta\mathbf{Q}| \approx |\mathbf{K}|\sqrt{\epsilon^2 + \vartheta^2}$ for a lattice mismatch $\epsilon$ and a twist $\vartheta$. Because the phase breaks the rotational symmetry, we solve the two-dimensional problem on a radial grid ($N = 420$, $R_{\max} = 60\,\mathrm{nm}$) times angular harmonics $|\ell| \leq L$, with $L \geq |\Delta\mathbf{Q}|R_{\max} + 16$ (`detune2d.py`). Increasing $L$ from 34 to 50 (56) changes the levels at $\epsilon = 1\%$ (4%) by less than $0.01\,\mu\mathrm{eV}$. Table S3 lists the results for $J_{\mathbf{Q}} = 20\,\mathrm{meV}$, $R_0 = 20\,\mathrm{nm}$, $w = 4\,\mathrm{nm}$ and $|\mathbf{K}| = 12.7\,\mathrm{nm}^{-1}$. For $|\mathbf{K}| = 11.9\,\mathrm{nm}^{-1}$, as used in the main text, the mismatch $\epsilon$ that belongs to a given $|\Delta\mathbf{Q}|$ is 7% larger.

**Table S3.** Ring ground level $E_0$ and splitting of the ground doublet versus mismatch.

| $\epsilon$ (%) | 0 | 0.1 | 0.3 | 0.5 | 1 | 2 | 3 | 4 | 6 | 10 |
|---|---|---|---|---|---|---|---|---|---|---|
| $E_0$ (meV) | −7.16 | −7.17 | −7.17 | −7.16 | −7.10 | −6.78 | −6.20 | −5.39 | −3.35 | −0.61 |
| splitting ($\mu$eV) | 0 | 12 | 37 | 59 | 101 | 121 | 85 | 28 | – | – |

**Two scales.**

- *Binding.* The ring binding hardly changes up to $\epsilon \approx 2\%$ and drops to half at $\epsilon_2 \approx 5.8\%$ (2.6% for $J_{\mathbf{Q}} = 3.5\,\mathrm{meV}$, Figure S1), where the kinetic cost $\hbar^2|\Delta\mathbf{Q}|^2/2M$ becomes comparable to $J_{\mathbf{Q}}/2$. Beyond this point the mixing falls off as $J_{\mathbf{Q}}^2 M/(\hbar^2|\Delta\mathbf{Q}|^2)$, and the system crosses over to the incommensurate ring of Section S4; the doublet is then no longer defined (dashes in Table S3).

- *Doublets.* The phase gradient $\Delta\mathbf{Q}$ couples angular momenta that differ by one and therefore mixes the two members of each doublet at first order. The resulting splitting is linear in $\epsilon$,

  $$\Delta E_{\mathrm{split}} \simeq \frac{\hbar^2|\Delta\mathbf{Q}|}{4MR_0}, \tag{S23}$$

  which reproduces the numerical values ($12.4\,\mu\mathrm{eV}$ at 0.1%, $59\,\mu\mathrm{eV}$ at 0.5%) within 4%. The doublet thus stays degenerate within a linewidth $\Gamma$ as long as $|\Delta\mathbf{Q}| < 4MR_0\Gamma/\hbar^2$, i.e. up to $\epsilon_1 \approx 0.33\%$ (or $\vartheta \approx 0.2^\circ$) for $\Gamma = 40\,\mu\mathrm{eV}$ and $R_0 = 20\,\mathrm{nm}$.

The doublets are therefore far more sensitive to the mismatch than the binding. Its tolerance grows with the skyrmion size, $\epsilon_1 \propto R_0$, but the next ring level must stay at least $2\Gamma$ above the doublet, which limits the radius to $R_0 \lesssim 32\,\mathrm{nm}$ for $\Gamma = 40\,\mu\mathrm{eV}$ (design window, Section S9.4). The best achievable tolerance is therefore $\epsilon_1 \approx 0.5\%$.

**Effective mismatch.** The phase gradient mixes the doublet members because it enters as a coupling $\mathbf{c}\cdot\nabla\phi_n$ of a fixed in-plane vector to the winding of the texture, which connects angular momenta that differ by one. Two further contributions have the same form:

- *Momentum dependence of the valley mixing.* Locally, the winding of the texture acts like a spin spiral with wave vector $\nabla\phi_n$ and shifts the momentum transferred between the valleys. In the convention of $H_{\mathrm{Kr}}$ above, the coupling becomes $|J(\mathbf{Q} + \nabla\phi_n)| \simeq |J_{\mathbf{Q}}| + \mathbf{j}\cdot\nabla\phi_n$, with $\mathbf{j} = \nabla_{\mathbf{q}}|J(\mathbf{q})|$ at $\mathbf{Q}$. A gradient of the phase of $J(\mathbf{q})$, in contrast, is a gauge transformation at this order and does not split the doublets, as we verified numerically.

- *Gradient term* of eq S9, generated by the nonresonant components. Its coefficient has opposite sign in the two valleys, $\mathbf{u}_{K'} = -\mathbf{u}_K$, so it acts identically on both components of a Kramers pair.

All three contributions add as vectors, and eq S23 generalizes to

$$\Delta E_{\text{split}} \simeq \frac{\hbar^2 |\Delta\mathbf{Q} - \Delta\mathbf{Q}^*|}{4MR_0}, \qquad \Delta\mathbf{Q}^* = \frac{2M}{\hbar^2}\Big[\langle|\sin\theta|\rangle\,\mathbf{j} - 2\langle\sin^2\theta\rangle\,\hbar\mathbf{u}_K\Big], \tag{S24}$$

where $\langle|\sin\theta|\rangle = 0.83$ and $\langle\sin^2\theta\rangle = 0.73$ are averages over the ring ground state ($J_{\mathbf{Q}} = 20\,\text{meV}$, $w = 4\,\text{nm}$). Table S4 confirms eq S24 within 3% (`gradient_comm.py`): the splittings are linear in $|\mathbf{j}|$ and $|\mathbf{u}_K|$, scale as $1/R_0$, and add for parallel but cancel for antiparallel contributions.

**Table S4.** Splitting of the ground doublet by couplings of the form $\mathbf{c}\cdot\nabla\phi_n$ ($J_{\mathbf{Q}} = 20\,\text{meV}$, $R_0 = 20\,\text{nm}$, $w = 4\,\text{nm}$ unless stated). $\xi_J = |\mathbf{j}|/|J_{\mathbf{Q}}|$.

| contribution | splitting ($\mu$eV) |
|---|---|
| valley-mixing gradient, $\xi_J = 0.01, 0.03, 0.1, 0.3\,\text{nm}$ | 4.2, 12.7, 41.9, 115 |
| $\xi_J = 0.1\,\text{nm}$ at $R_0 = 10$ and $30\,\text{nm}$ | 88, 27 |
| gradient term, $\hbar u_K = 0.1, 0.5, 1\,\text{meV nm}$ | 3.7, 18.3, 36.5 |
| mismatch $\epsilon = 0.1\%$ | 12.4 |
| $\xi_J = 0.03\,\text{nm}$ and $\epsilon = 0.1\%$; $\Delta\mathbf{Q}$ parallel, perpendicular, antiparallel to $\mathbf{j}$ | 0.3, 17.7, 25.0 |
| $\hbar u_K = 0.34\,\text{meV nm}$ and $\epsilon = 0.1\%$; $\Delta\mathbf{Q}$ antiparallel, parallel to $\mathbf{u}_K$ | 0.1, 24.8 |

**Consequences.** The point of exact degeneracy thus moves from commensurability to $\Delta\mathbf{Q}^*$, which is a property of the interface, and the tolerance $\epsilon_1$ applies to $|\Delta\mathbf{Q} - \Delta\mathbf{Q}^*|$. With $\xi_J = |\nabla_{\mathbf{q}} \ln|J(\mathbf{q})||$ at $\mathbf{Q}$, the valley-mixing contribution corresponds to a mismatch

$$\epsilon^* \approx 0.35\% \times \frac{\xi_J}{0.1\,\text{nm}} \times \frac{|J_{\mathbf{Q}}|}{20\,\text{meV}}. \tag{S25}$$

For orientation, a Gaussian form factor of range $r_J$ gives $\xi_J = |\mathbf{Q}|r_J^2/2 \approx 0.06\,\text{nm}$ for $r_J = 0.1\,\text{nm}$. In the plane spanned by strain and twist, the splitting vanishes linearly at the single point $\Delta\mathbf{Q} = \Delta\mathbf{Q}^*$, a conical intersection that can be located by tuning. A full scan on a $21 \times 21$ grid of strain and twist for $J_{\mathbf{Q}} = 3.5\,\text{meV}$, $w = 6\,\text{nm}$ and $\xi_J = 0.3\,\text{nm}$ (`cone_scan.py`, Figure 5 of the main text) confirms this picture. A cone $\Delta E_{\text{split}} \propto |\Delta\mathbf{Q} - \Delta\mathbf{Q}^*|$ with a slope of $13.2\,\mu\text{eV}$ per 0.1% fits all 441 points with an rms deviation of $1.5\,\mu\text{eV}$, and its apex lies at $|\Delta\mathbf{Q}^*|/|\mathbf{K}| = 0.15\%$, parallel to $\mathbf{j}$ as predicted by eq S24; the estimate for $\epsilon^*$ above, obtained for $w = 4\,\text{nm}$, gives 0.18%. The vector $\mathbf{j}$ can be determined from first principles with a long-period spin spiral of wave vector $\mathbf{k}$ superposed on the AFM order: the two Kramers pairs then see $J(\mathbf{Q} \pm \mathbf{k})$, and $\mathbf{j}\cdot\hat{\mathbf{k}} \simeq [|J(\mathbf{Q}+\mathbf{k})| - |J(\mathbf{Q}-\mathbf{k})|]/2|\mathbf{k}|$.

# S9 Robustness

Unless stated otherwise, the robustness analyses below use $J_{\mathbf{Q}} = 20\,\text{meV}$ and $w = 4\,\text{nm}$, for which all effects are largest in absolute terms. The figures of the main text use $J_{\mathbf{Q}} = 3.5\,\text{meV}$ and $w = 6\,\text{nm}$, representative of a proximity exchange of a few meV. The splittings caused by deformations and by the phase gradient are set by the rotor scale $\hbar^2/MR_0^2$ and do not depend on $J_{\mathbf{Q}}$. The shift $\epsilon^*$ of the degeneracy point, in contrast, scales with $J_{\mathbf{Q}}$ (eq S24) and is correspondingly smaller for $J_{\mathbf{Q}} = 3.5\,\text{meV}$.

## S9.1 Structural valley mixing

At a commensurate interface, the $\sqrt{3} \times \sqrt{3}$ lattice potential of the substrate also has a Fourier component at $\mathbf{Q} = \mathbf{K}' - \mathbf{K}$. It mixes the valleys without any magnetic origin,

$$H_V = V_{\mathbf{Q}} e^{i\varphi} \tau_+ + \text{h.c.}, \tag{S26}$$

uniformly and independently of the spin, with a phase $\varphi$ relative to the out-of-plane part of the staggered exchange. In the four-state model, $H_V$ couples $K\uparrow$ with $K'\uparrow$ and $K\downarrow$ with $K'\downarrow$ within

the same partial wave, so it leaves the conserved angular momentum unchanged. Since magnitude and phase depend on the registry, we treat them as parameters. In a uniform Néel domain, the $K$–$K'$ splitting of the two spin channels is $|2V_{\mathbf{Q}} \pm J_{\mathbf{Q}}|$. If the two spin channels are related by symmetry, their splittings must be equal, which implies $\varphi = \pi/2$; we take this as the reference case and $\varphi = 0$ as the least favourable one.

Because $H_V$ couples the lower Kramers pair only to states $2\lambda_c$ higher in energy, it shifts the wall and the background by the same amount, $-|V_{\mathbf{Q}}|^2/2\lambda_c$, and drops out of the ring depth to second order. Exact ring calculations confirm this (Figure S2). For $\varphi = \pi/2$ the binding changes by less than 7% up to $|V_{\mathbf{Q}}| = 6\,\mathrm{meV}$, and the ground doublet remains exactly degenerate. For $\varphi = 0$, $H_V$ acts on the two members of the lower pair with opposite signs outside the wall, much like a sublattice imbalance; even then, the doublet splitting stays below $10\,\mu\mathrm{eV}$ for $|V_{\mathbf{Q}}| \approx 1.5\,\mathrm{meV}$, well below the linewidth.

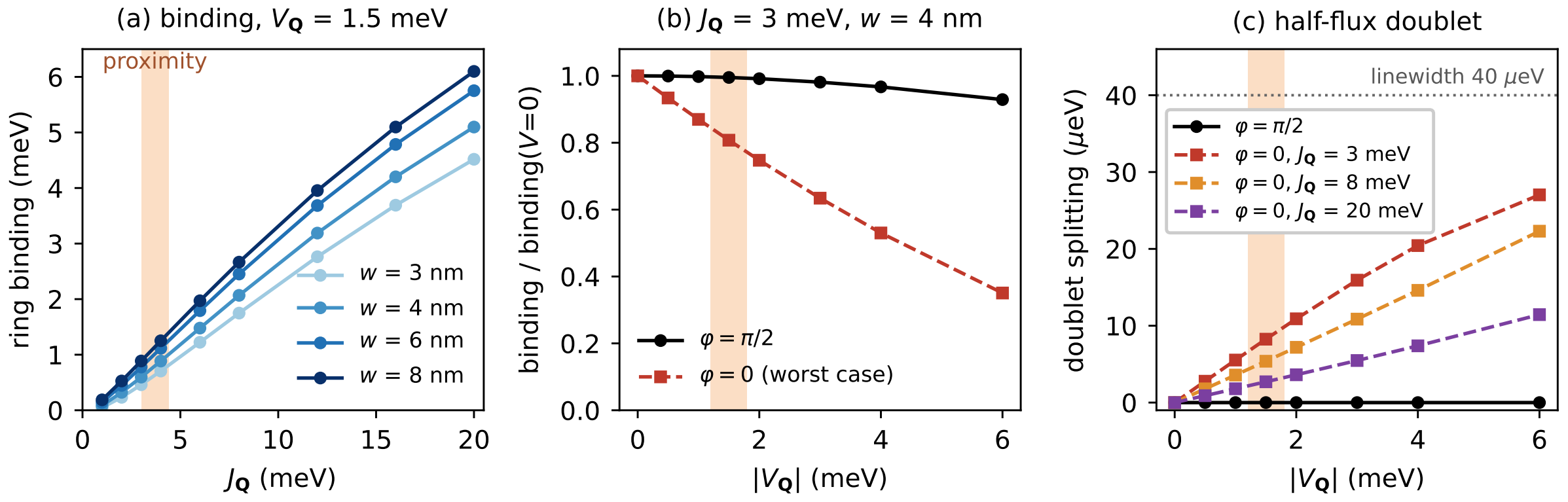



**Figure S2.** Structural valley mixing ($\lambda_c = 18\,\mathrm{meV}$, $R_0 = 20\,\mathrm{nm}$). (a) Ring binding versus $J_{\mathbf{Q}}$ for $|V_{\mathbf{Q}}| = 1.5\,\mathrm{meV}$, $\varphi = \pi/2$ and wall widths 3–8 nm; shaded: proximity-scale values. (b) Binding relative to $V_{\mathbf{Q}} = 0$ for $J_{\mathbf{Q}} = 3\,\mathrm{meV}$, $w = 4\,\mathrm{nm}$. (c) Splitting of the ground doublet; for $\varphi = \pi/2$ it vanishes identically. Shaded in (b, c): $|V_{\mathbf{Q}}|$ comparable to $J_{\mathbf{Q}}/2$. Code: `comm_V.py`.

Figure S3 extends these cuts to the full plane of $J_{\mathbf{Q}}$ and $|V_{\mathbf{Q}}|$. For $\varphi = \pi/2$ the contours of the binding are vertical, i.e. the binding is set by $J_{\mathbf{Q}}$ alone, and the doublet is degenerate everywhere. For $\varphi = 0$, $|V_{\mathbf{Q}}| = 6\,\mathrm{meV}$ reduces the binding by a factor of about three for $J_{\mathbf{Q}} = 3\,\mathrm{meV}$ and of about two for $J_{\mathbf{Q}} = 20\,\mathrm{meV}$, while the doublet splitting of bound ring states stays below $30\,\mu\mathrm{eV}$ in the whole range. Structural valley mixing therefore does not lift the doublets; what limits the effect is $J_{\mathbf{Q}}$, through the ring binding.

## S9.2 Residual sublattice imbalance

For $\delta \neq 0$ the uniform part adds $\frac{\bar{J}\delta}{2} n_z \varrho_z$ within the pair (Section S2), and the pseudospin field becomes

$$\mathbf{b}_\varrho = \left( \tfrac{J_{\mathbf{Q}}}{2} \sin\theta \cos\phi_n,\ \tfrac{J_{\mathbf{Q}}}{2} \sin\theta \sin\phi_n,\ \tfrac{\bar{J}\delta}{2} \cos\theta \right). \tag{S27}$$

This field now covers the whole sphere, with a total Berry flux of $2\pi$ distributed over the skyrmion. At the wall, however, $\cos\theta = 0$, so a loop centred there still encloses the phase $\pi$, and deviations arise only from the finite width of the ring states. Adding the term to eq S17 ($J_{\mathbf{Q}} = 20\,\mathrm{meV}$, $w = 4\,\mathrm{nm}$) gives the splittings listed in Table S5, far below the rotor spacing of $0.2\,\mathrm{meV}$.

**Table S5.** Splitting of the ground doublet ($\ell = 0, -1$) by a residual imbalance.

| $\bar{J}\delta$ (meV) | 0 | 1 | 2 | 5 | 10 |
| --- | --- | --- | --- | --- | --- |
| splitting ($\mu$eV) | 0 | 1 | 2 | 6 | 15 |

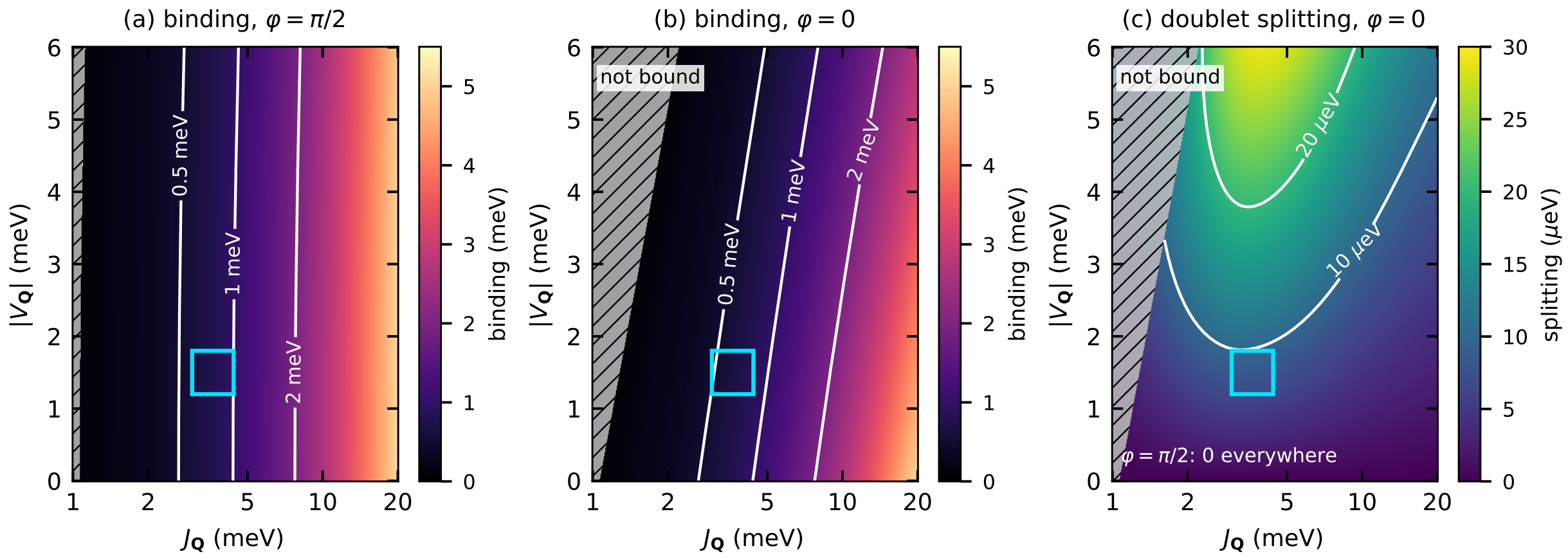


**Figure S3.** Ring binding and doublet splitting in the plane of magnetic ($J_{\mathbf{Q}}$) and structural ($|V_{\mathbf{Q}}|$) valley mixing ($\lambda_c = 18\,\text{meV}$, $R_0 = 20\,\text{nm}$, $w = 4\,\text{nm}$). (a, b) Ring binding for $\varphi = \pi/2$ and $\varphi = 0$. (c) Splitting of the ground doublet for $\varphi = 0$; for $\varphi = \pi/2$ it vanishes identically. Hatched: no bound ring state (binding below 0.1 meV). Box: proximity-scale values. Values between the computed points ($J_{\mathbf{Q}} = 1$, 2, 3, 4, 6, 8, 12, 16, 20 meV; $|V_{\mathbf{Q}}| = 0$–6 meV in eight steps) are interpolated by bicubic splines. Code: `comm_V_map.py`, `comm_V_map2d.py`.

### S9.3 Elliptical and deformed skyrmions

**Symmetry.** Two operations protect the doublets.

1. The antiunitary operation $\Theta = \varrho_x \mathcal{K}$, complex conjugation followed by the exchange of the pair components, leaves the pair Hamiltonian invariant for any in-plane pseudospin field, because $\mathcal{K}$ reverses $\varrho_y$ and $\mathbf{p}$ and the exchange restores $\varrho_y$. It satisfies $\Theta^2 = 1$ and maps the $K$ angular momentum $\ell$ onto $-\ell - \nu$.

2. If the texture has a twofold axis, the rotation $\phi \to \phi + \pi$ followed by $\varrho_z$, denoted $\mathcal{C}$, is a symmetry for odd $\nu$: the rotation reverses the in-plane field, and $\varrho_z$ restores it. $\mathcal{C}$ anticommutes with $\Theta$, so the antiunitary operation $\mathcal{C}\Theta$ squares to $-1$, and every level is doubly degenerate, as for the Kramers pairs of spin-$\frac{1}{2}$ particles. Note that $\mathcal{C}\Theta$ is not time reversal, which the magnet breaks.

More generally, an $n$-fold axis combined with a pseudospin rotation about $\varrho_z$ sorts the states by $\ell \bmod n$, while $\Theta$ relates $\ell$ and $-\ell - \nu$. The two states lie in different sectors, and therefore remain degenerate, unless $2\ell + \nu$ is a multiple of $n$; for $n = 2$ and odd $\nu$ this never happens. Consequently:

- deformations with a twofold axis, such as an ellipse, preserve all doublets $(\ell, -\ell - \nu)$ exactly, with or without a mirror axis;

- a threefold axis preserves the ground doublet $(0, -1)$ but not the doublet $(1, -2)$;

- deformations without a rotation axis lift the doublets; a mirror axis alone does not protect them;

- a constant helicity $\chi$ can be gauged away and does not matter;

- the imbalance term $\propto \bar{J}\delta\,\varrho_z$ breaks $\Theta$ (Table S5), and couplings $\mathbf{c} \cdot \nabla\phi_n$ break $\mathcal{C}$ (Section S8).

**Two-dimensional calculation.** For deformed skyrmions we take an angle-dependent wall radius $R_0(\phi)$ and solve the full problem on a radial grid times a basis of angular harmonics $|\ell| \leq 10$, which are coupled by the angular Fourier components of the potentials. Figure S4 and Table S6 summarize the results.

**Table S6.** Level splittings ($\mu$eV) for walls $R_0[1 + \zeta f(\phi)]$ ($R_0 = 20$ nm, $w = 4$ nm; commensurate: $J_{\mathbf{Q}} = 20$ meV; incommensurate: $\kappa = -5$ meV), for $\zeta = 0.1$ and $0.2$ (`deform_table.py`).

| $f(\phi)$ | rotation axis, mirror | ground doublet | doublet $(1, -2)$ | incomm. $m = \pm 1$ |
| --- | --- | --- | --- | --- |
| $\cos 2\phi$ (ellipse) | 2, yes | 0, 0 | 0, 0 | 21, 59 |
| $\cos 2\phi + \frac{1}{2} \sin 4\phi$ | 2, no | 0, 0 | 0, 0 | 34, 104 |
| $\cos 4\phi$ | 4, yes | 0, 0 | 0, 0 | 0, 0 |
| $\cos 3\phi$ | 3, yes | 0, 0 | 55, 153 | 0, 0 |
| $\cos 2\phi + \cos 3\phi$ | none, yes | 62, 177 | 71, 236 | 15, 1 |
| $\cos 2\phi + \sin(3\phi + 0.7)$ | none, no | 57, 142 | 75, 218 | 23, 41 |

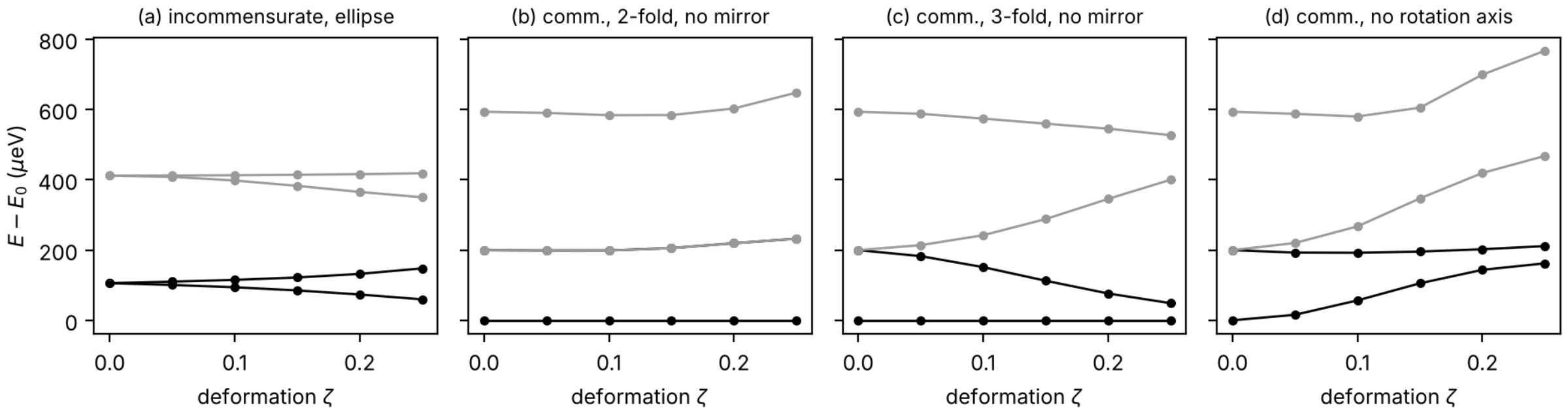


**Figure S4.** Lowest levels relative to the ground state versus deformation $\zeta$. (a) Incommensurate ring, elliptical wall: $m = \pm 1$ split. (b) Commensurate ring, $\cos 2\phi + \frac{1}{2} \sin 4\phi$ (twofold axis, no mirror): all doublets remain degenerate. (c) Commensurate ring, $\cos 3\phi + \frac{1}{2} \sin 6\phi$ (threefold axis, no mirror): the ground doublet remains degenerate, the doublet $(1, -2)$ splits. (d) Commensurate ring, $\cos 2\phi + \sin(3\phi + 0.7)$ (no rotation axis): all doublets split. Black: first and second excited level; grey: third and fourth.

**Design window.** Taken together, the criteria of this work define the AFM skyrmions for which the doublets are observable (Figure 7 of the main text):

- $R_0 \geq 3w$ (ring separated from the core);
- $w \geq 2$ nm (exciton small compared with the wall);
- the next rotor level at least $2\Gamma$ above the doublet;
- ring binding $\geq 0.5$ meV (about $6k_BT$ at 1 K);
- splitting by the effective mismatch, $\hbar^2|\Delta\mathbf{Q} - \Delta\mathbf{Q}^*|/4MR_0 \leq \Gamma$ (eq S24);
- shape splitting of the ground doublet $\leq \Gamma$ (zero for a texture with a rotation axis);
- odd vorticity.

Binding and level spacing are taken from exact solutions on a logarithmic grid of 41 radii (2–80 nm) and 35 wall widths (0.5–12 nm) for each $J_{\mathbf{Q}}$, interpolated by bicubic splines in $(\ln R_0, \ln w)$ (`fig7_window.py`). Where no second ring level is bound, the level spacing is measured to the continuum edge. Deformations of relative amplitude 0.1 without a rotation axis split the ground doublet by about 60 $\mu$eV at $R_0 = 20$ nm (Table S6), so the texture must keep a rotation axis to within a few per cent. For $J_{\mathbf{Q}} = 3.5$ meV, $\Gamma = 40$ $\mu$eV and an effective mismatch $|\Delta\mathbf{Q} - \Delta\mathbf{Q}^*|/|\mathbf{K}| = 0.1\%$, the window spans $R_0 \approx 10$–$32$ nm and $w \approx 2.5$–$10$ nm, with bindings of 0.5–1.3 meV. The upper bounds ($R_0 \lesssim 32$ nm, $w \leq R_0/3$) do not depend on $J_{\mathbf{Q}}$, whereas the lower bounds move to larger textures as $J_{\mathbf{Q}}$ decreases; below $J_{\mathbf{Q}} \approx 1.7$ meV no window remains. We discuss the dependence on the linewidth next.

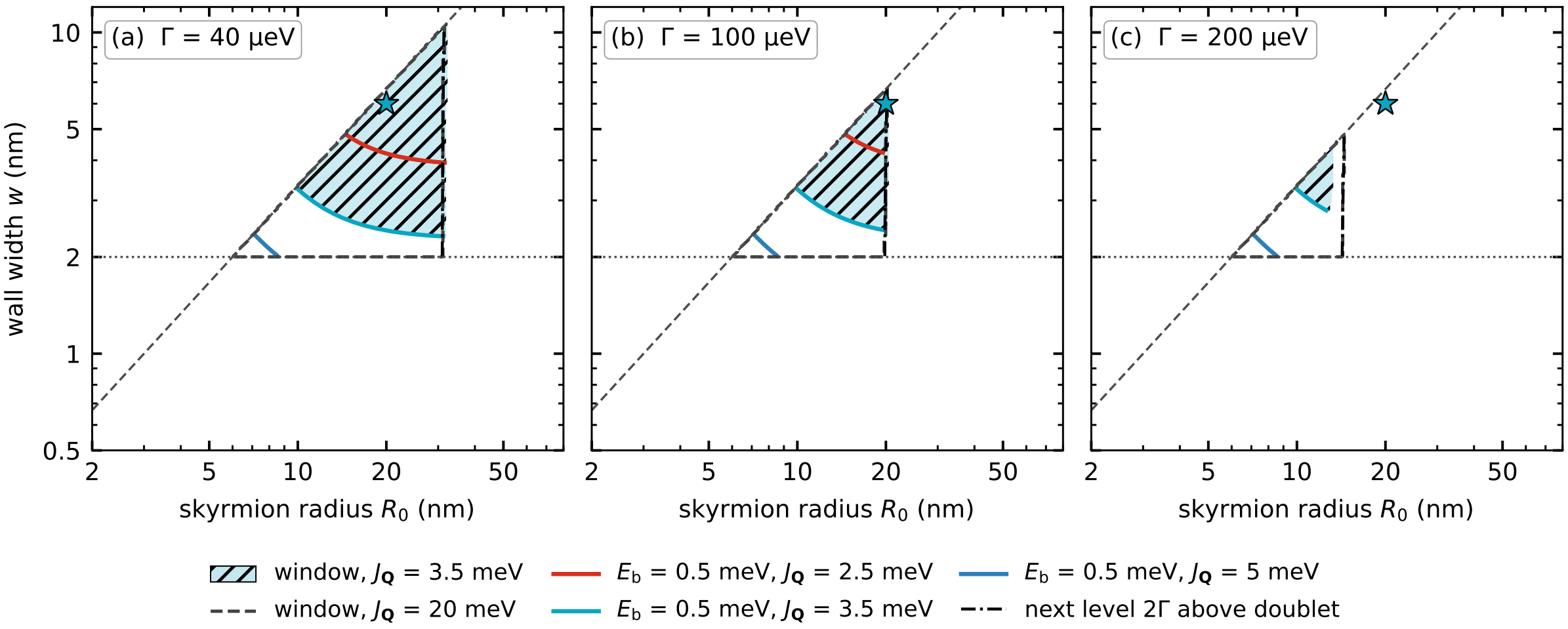


**Figure S5.** Design window for linewidths $\Gamma = 40$, 100 and $200\,\mu\text{eV}$. Hatched: window for $J_{\mathbf{Q}} = 3.5\,\text{meV}$; grey dashed outline: window for $J_{\mathbf{Q}} = 20\,\text{meV}$, the limit set by geometry and level spacing alone. Coloured lines: binding of $0.5\,\text{meV}$ for $J_{\mathbf{Q}} = 2.5$, 3.5 and $5\,\text{meV}$ inside the geometric limits. Dash-dotted: next ring level $2\Gamma$ above the ground doublet. Dashed and dotted grey: $R_0 = 3w$ and $w = 2\,\text{nm}$. Star: reference texture.

### S9.4 Linewidth

The design window of the main text assumes a linewidth $\Gamma = 40\,\mu\text{eV}$, the half width at half maximum of a Lorentzian line. Broader lines shrink it only from the side of large textures (Figure S5). Since the spacing to the next ring level scales as $\hbar^2/MR_0^2$, the largest admissible radius scales as $R_0^{\max} \approx 32\,\text{nm} \times (40\,\mu\text{eV}/\Gamma)^{1/2}$, and the condition $w \leq R_0/3$ lowers the largest wall width accordingly. For $J_{\mathbf{Q}} = 3.5\,\text{meV}$ the window spans $R_0 \approx 10$–$20\,\text{nm}$ and $w \approx 2.4$–$7\,\text{nm}$ at $\Gamma = 100\,\mu\text{eV}$, with the reference texture ($R_0 = 20\,\text{nm}$, $w = 6\,\text{nm}$) on its edge, and shrinks to $R_0 \approx 10$–$13\,\text{nm}$ and $w \approx 3$–$4.5\,\text{nm}$ at $\Gamma = 200\,\mu\text{eV}$. For $J_{\mathbf{Q}} = 2.5\,\text{meV}$ no window remains at $\Gamma = 200\,\mu\text{eV}$. The lower bounds, set by the binding and the exciton size, do not depend on $\Gamma$, and the mismatch criterion even becomes less restrictive for broader lines. Skyrmions of $20\,\text{nm}$ therefore require linewidths of $0.1\,\text{meV}$ or below; if the lines are broader, smaller skyrmions with narrow walls are favoured.

### S9.5 Size dispersion and ensembles

Real samples host skyrmions of different sizes. To model this, we drew 400 radii from a log-normal distribution with mean $20\,\text{nm}$ and relative width $\sigma_R = 10\%$ and $20\%$, kept $w = 6\,\text{nm}$ and solved the ring problem exactly for each texture (Figure S6). *Far field.* A plane wave couples only to the $m = 0$ component, i.e. to the $\ell = 0$ state in $\sigma^+$ and to its Kramers partner $\ell = -1$ in $\sigma^-$, and the two lines coincide for every skyrmion. Weighted with the oscillator strength of each texture, the ensemble line of the ring ground state broadens from $2\Gamma = 80\,\mu\text{eV}$ to 88 and $110\,\mu\text{eV}$ FWHM for $\sigma_R = 10$ and $20\%$, while its centre stays at a binding of $1.00\,\text{meV}$. Size dispersion therefore does not wash out the ring line, but the far field alone cannot distinguish a half-integer from an integer rotor. *Near field.* For each skyrmion, an OAM-resolved measurement compares the $m = 0$ and $m = \pm 1$ channels in $\sigma^+$. At a commensurate interface the $m = -1$ channel stays degenerate with $m = 0$ for every size; only the mismatch splits the two, by $11.8 \pm 2.5\,\mu\text{eV}$ for an effective mismatch of $0.1\%$ and $\sigma_R = 20\%$. The $m = +1$ channel lies $230 \pm 80\,\mu\text{eV}$ higher, and fewer than $1\%$ of the skyrmions bring it below $2\Gamma$. At an incommensurate interface, both $m = \pm 1$ channels lie $128 \pm 65\,\mu\text{eV}$ above $m = 0$, and for $24\%$ of the skyrmions they fall below $2\Gamma$. The signature of the commensurate interface, one OAM channel locked to $m = 0$ and the opposite one shifted, is thus a property of each individual texture and survives a broad size distribution, which only

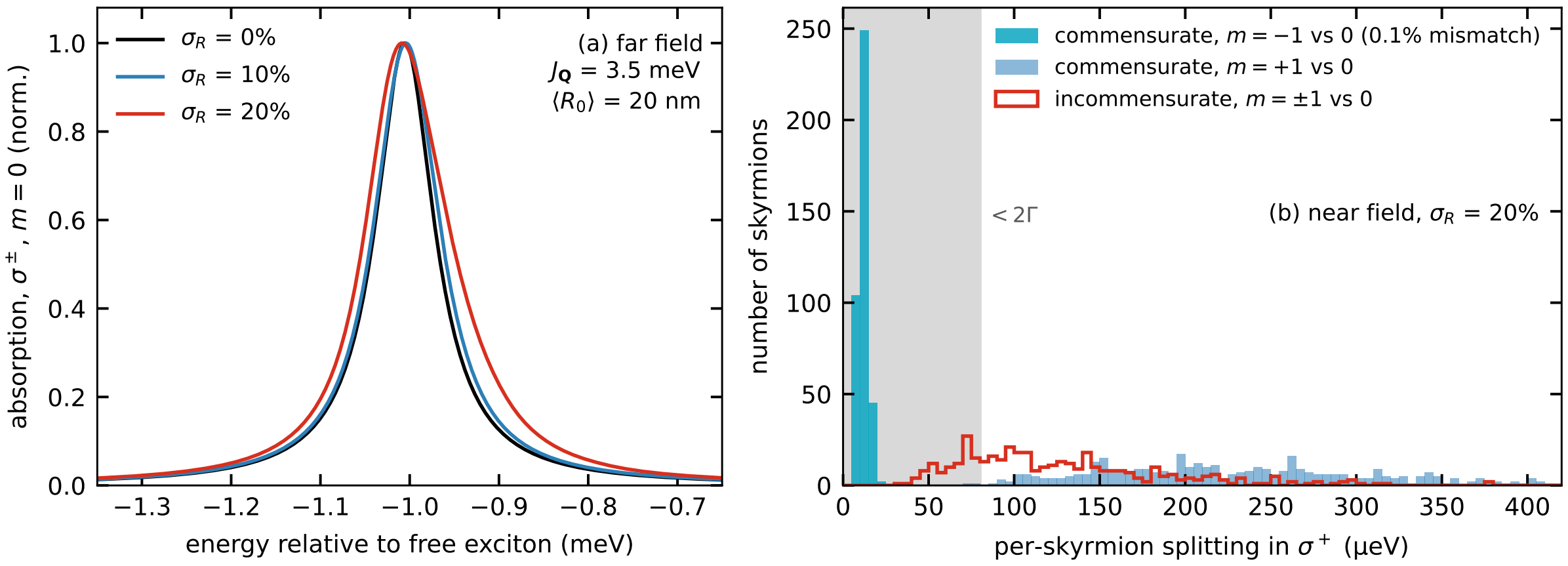


**Figure S6.** Skyrmion-size dispersion ($J_{\mathbf{Q}} = 3.5\,\text{meV}$, $w = 6\,\text{nm}$, log-normal radii with mean 20 nm, $\Gamma = 40\,\mu\text{eV}$). (a) Far-field absorption of the ring ground state ($m = 0$, identical in $\sigma^+$ and $\sigma^-$) for relative widths $\sigma_R = 0$, 10 and 20%. (b) Per-skyrmion splittings in $\sigma^+$ for $\sigma_R = 20\%$: commensurate $m = -1$ versus $m = 0$ (split only by a mismatch of 0.1%), commensurate $m = +1$ versus $m = 0$, and incommensurate $m = \pm 1$ versus $m = 0$ ($\kappa = -5\,\text{meV}$). Grey: below $2\Gamma$.

affects the shifted channel.

## S10 Optical weights and material assumptions

**Optical weights.** An OAM spot with circular polarization $\sigma^{\pm}$ has the profile $g_m(R)e^{im\phi}$, $g_m = (R/s)^{|m|}e^{-R^2/2s^2}$. For an interlayer exciton, $\sigma^+$ couples to the $K$ component (hole in $K$) and $\sigma^-$ to the $K'$ component (hole in $K'$). With the radial functions of eq S17, the weights are

$$I_{\sigma^+}(m) = \delta_{m,\ell}\left| \int dR\,\sqrt{R}\,g_m(R)f(R) \right|^2, \qquad I_{\sigma^-}(m) = \delta_{m,\ell+\nu}\left| \int dR\,\sqrt{R}\,g_m(R)g(R) \right|^2, \tag{S28}$$

broadened by Lorentzians. For $\nu = 1$, the ground doublet $\{\ell = 0, -1\}$ is bright for $(\sigma^+, m = 0)$, $(\sigma^+, m = -1)$, $(\sigma^-, m = +1)$ and $(\sigma^-, m = 0)$. These assignments, like Figure 6 of the main text, use the winding of eq S16 with $\nu = 1$. For the opposite winding, i.e. in $\mathcal{P}_-$ with $\nu = 1$ or in $\mathcal{P}_+$ with $\nu = -1$, $m = +1$ and $m = -1$ are interchanged. The mirrored patterns $(\sigma^{\pm}, m) \leftrightarrow (\sigma^{\mp}, -m)$ follow from the degeneracy of $\ell$ and $-\ell - \nu$ within one pair. In the incommensurate ring, both polarizations show $m = 0$ at the ground level and $m = \pm 1$ together one rotor quantum higher. Because of the valley coherence, the peak weights in the commensurate case are reduced to about 0.25–0.4 of the incommensurate values.

**Material assumptions.**

- *Which pair.* The ring forms in the lower pair $\mathcal{P}_-$ of the proximitized conduction band (Section S7). Depending on the sign of the conduction-band splitting, its spin is parallel or antiparallel to that of the top valence band in the same valley.

- *Brightness.* For the band ordering of typical TMD heterobilayers, the lowest $K$–$K$ interlayer exciton built from this pair is a spin singlet for R stacking and a spin triplet for H stacking. Both are optically active with circular valley selection rules.[5]

- *Stacking reversal.* In H stacking, the hole valley that pairs with a given electron valley is interchanged. The OAM channel degenerate with $m = 0$ in $\sigma^+$ is therefore $m = -1$ for one stacking and $m = +1$ for the other.

- *Caveat.* Whether the lowest interlayer exciton is momentum-direct is still debated;[6] our analysis applies to $K$–$K$ excitons.

**Representative heterobilayers.** Table S7 collects the parameters of interlayer excitons in three well-studied TMD heterobilayers and evaluates the ring for each of them at the reference values of the main text ($J_{\mathbf{Q}} = 3.5\,\text{meV}$, $R_0 = 20\,\text{nm}$, $w = 6\,\text{nm}$, $V_{\mathbf{Q}} = 0$). Two properties of the semiconductor enter: the exciton mass $M$, which sets the rotor spacing, and the Ising coupling $\lambda_c$ (half the conduction-band splitting) of the electron layer, which faces the magnet. For a W-based electron layer $\lambda_c$ is negative, but only $|\lambda_c|$ enters the ring depth. Three conclusions follow. (i) For $|\lambda_c| \gtrsim 10\,\text{meV}$ the ring binding is 0.8–1.0 meV and nearly independent of $\lambda_c$, as in Figure 3c of the main text; the minimal $J_{\mathbf{Q}}$ for a binding of 0.5 meV is 2.2–2.6 meV. (ii) A small conduction-band splitting, as in the electron layer of the first heterobilayer in the table, reduces the binding to 0.37–0.42 meV and raises the minimal $J_{\mathbf{Q}}$ to 5–7.5 meV, so electron layers with $|\lambda_c| \gg J_{\mathbf{Q}}$ are preferable. Among the Mo-based compounds, $MoTe_2$ has the largest conduction-band splitting, and the pair $MoTe_2/WTe_2$ reproduces the reference values of the main text almost exactly. Its drawback is that monolayer 2H-$WTe_2$ is metastable and that its interlayer excitons have so far only been predicted. (iii) A lighter exciton increases the rotor spacing, to 0.32 meV for $M = 0.62\,m_0$, and relaxes the linewidth requirement accordingly. The measured linewidths of free interlayer excitons in hBN-encapsulated samples (5–10 meV) are still far above the rotor spacing. The narrow lines of localized interlayer excitons (0.2–1 meV) and the long lifetimes (ns to ms), however, show that the intrinsic limit is much lower. Resolving the rotor levels therefore requires samples in which the localization is dominated by the ring rather than by extrinsic disorder.

**Table S7.** Interlayer excitons in representative TMD heterobilayers and the resulting ring. Masses $M = m_e + m_h$ from first-principles band masses,[7] in brackets with the heavier electron masses from magneto-optics;[8] $\lambda_c$: half the conduction-band splitting of the electron layer.[7] Experimental values: emission energy $E_{\text{IX}}$, linewidth (FWHM) and lifetime at low temperature for hBN-encapsulated samples.[5,9–12] Model values for $J_{\mathbf{Q}} = 3.5\,\text{meV}$, $R_0 = 20\,\text{nm}$, $w = 6\,\text{nm}$: ring binding $E_b$, spacing $\Delta E_{\text{rot}}$ to the next ring level, minimal $J_{\mathbf{Q}}$ for $E_b = 0.5\,\text{meV}$, and trapping temperature $T^*$ for one skyrmion per $\mu\text{m}^2$ (Section S12); values in brackets for the heavier masses. –: not reported in the cited works.

| (a) semiconductor<br>electron/hole layer | $M$ ($m_0$) | $\lambda_c$ (meV) | $E_{\text{IX}}$ (eV) | linewidth | lifetime |
|---|---|---|---|---|---|
| $MoS_2/WSe_2$[11] | 0.83 (1.06) | 1.5 | $\approx 1.0$ | – | – |
| $MoSe_2/WSe_2$[5,9,10] | 0.85 (1.2) | 11 | 1.35–1.40 | 5–10 meV; 0.2 meV[a] | 1.8 ns; 10–800 ns |
| $WS_2/WSe_2$[12] | 0.62 | $-16$ | $\approx 1.4$ | $\approx 1$ meV[a] | $\mu$s–0.2 ms |
| $MoTe_2/WTe_2$[b] | 0.9–1.1[c] | 18 | – | – | – |
| reference (main text) | 1.01 | 18 | | | |

| (b) ring for $J_{\mathbf{Q}} = 3.5\,\text{meV}$, $R_0 = 20\,\text{nm}$, $w = 6\,\text{nm}$<br>electron/hole layer | $E_b$ (meV) | $\Delta E_{\text{rot}}$ ($\mu$eV) | $J_{\mathbf{Q}}^{\text{min}}$ (meV) | $T^*$ (K) |
|---|---|---|---|---|
| $MoS_2/WSe_2$ | 0.37 (0.42) | 216 (184) | 7.5 (4.9) | 0.9 (1.0) |
| $MoSe_2/WSe_2$ | 0.86 (0.96) | 244 (178) | 2.3 (2.1) | 2.0 (2.2) |
| $WS_2/WSe_2$ | 0.79 | 316 | 2.6 | 1.9 |
| $MoTe_2/WTe_2$[b] | 0.92–0.98 | 194–233 | 2.1–2.2 | 2.1–2.2 |
| reference (main text) | 0.95 | 210 | 2.2 | 2.2 |

[a] localized interlayer excitons (moiré or strain traps).

[b] predicted type-II alignment with the electron in $MoTe_2$;[13] monolayer 2H-$WTe_2$ is metastable (the stable phase is $1T'$), and interlayer excitons have not been reported.

[c] $m_e$ of $MoTe_2$ (0.53–0.62)[7] plus an assumed hole mass of 0.35–0.5 for 2H-$WTe_2$, comparable to the W-based compounds.

# S11 Exciton form factor, intralayer excitons and the director term

**Form factor.** In an interlayer exciton only the electron couples, at the position $\mathbf{R} + (m_h/M)\mathbf{r}$. Averaging over the relative wave function $|\psi_{\text{rel}}(\mathbf{r})|^2$ convolves the wall profile with a kernel of width $(m_h/M)a_B \approx 1\,\text{nm}$. This changes $V_{\text{ring}}$ and the spectra by a relative amount of order $[(m_h/M)a_B/w]^2 \approx 6\%$ for $w = 4\,\text{nm}$, and by less for wider walls. The Berry phase of a closed loop is unaffected.

**Intralayer excitons.** If both carriers couple, each acquires $\nu\pi$, and the exciton as a whole acquires $\gamma_e - \gamma_h = 0$, so its ring states form an integer rotor. The bright states are coherent superpositions of $KK$ and $K'K'$ excitons with equal OAM. Their relative phase $\chi_e - \chi_h$ is fixed by the registry and does not depend on $\phi$, so the emission is linearly polarized along a uniform axis.

**Director term.** Symmetry also allows a coupling of the linear polarization of the bright exciton ($\boldsymbol{\rho}$ in the $\sigma^{\pm}$ basis) to the in-plane director:

$$H_\beta = \beta\left[(n_x^2 - n_y^2)\rho_x + 2n_x n_y \rho_y\right] = \beta \sin^2\theta\,[\cos 2\phi_n\,\rho_x + \sin 2\phi_n\,\rho_y]. \tag{S29}$$

The term is even in $\mathbf{n}$ and pins the polarization axis to $\phi_n$, so Néel skyrmions emit radially and Bloch skyrmions azimuthally polarized light. We expect its microscopic magnitude to be large for intrinsic AFM excitons, whose dipole is locked to $\mathbf{n}$, and small for proximity coupling; here it remains a free parameter of the model.

# S12 Temperature

OAM-resolved absorption starts from the empty crystal and needs no thermal population. Trapping, by contrast, requires the ring binding to win over the entropy of free motion. For one skyrmion per area $A_{\text{sk}}$,

$$\frac{N_{\text{ring}}}{N_{\text{free}}} \simeq \frac{2\pi R_0\,\lambda_{\text{th}}}{A_{\text{sk}}}\,e^{E_b/k_BT}, \qquad \lambda_{\text{th}} = \sqrt{\frac{2\pi\hbar^2}{Mk_BT}}, \tag{S30}$$

which follows from the partition functions of a ring (one-dimensional motion along $2\pi R_0$ with a transverse bound state $E_b$) and of free two-dimensional motion. Setting this ratio to one defines the trapping temperature $T^*$ (Table S8). Within the ring, the rotor spacing ($0.2\,\text{meV}$) is comparable to $k_BT$ at $4\,\text{K}$ ($0.34\,\text{meV}$), so several angular-momentum states are populated in emission.

**Table S8.** Ring binding from the four-state model and trapping temperature $T^*$ ($R_0 = 20\,\text{nm}$; $w = 4\,\text{nm}$, [a]$w = 6\,\text{nm}$).

| $J_{\mathbf{Q}}$ (meV) | $\lambda_c$ (meV) | $E_b$ (meV) | $T^*$, $A_{\text{sk}} = 1\,\mu\text{m}^2$ | $T^*$, $A_{\text{sk}} = 0.01\,\mu\text{m}^2$ |
| --- | --- | --- | --- | --- |
| 3.5 | 10 | 0.90[a] | 2 K | 9 K |
| 3.5 | 18 | 0.95[a] | 2 K | 9 K |
| 20 | 10 | 3.8 | 8 K | 26 K |
| 20 | 20 | 5.3 | 11 K | 34 K |
| 40 | 10 | 5.2 | 10 K | 33 K |
| 40 | 20 | 8.7 | 17 K | 50 K |
| 60 | 20 | 10.6 | 20 K | 58 K |

# S13 Transport

**Galilean boost.** For a texture moving at constant velocity $\mathbf{v}$, both components of the pair receive the same boost $e^{iM\mathbf{v}\cdot\mathbf{R}/\hbar}$, because the valley mixing transfers exactly $\mathbf{K}' - \mathbf{K}$ and the

valleys are degenerate. In the co-moving frame the pair Hamiltonian is therefore unchanged, apart from $\frac{1}{2}Mv^2$ ($0.26\,\mu\text{eV}$ at $300\,\text{m/s}$) and a small term from the time dependence of the Berry connection, and the valley mixing suffers no Doppler detuning.

**Acceleration.** In the co-moving frame, an acceleration $\dot{v}$ adds the force $M\dot{v}$. Escape from a ring of width $w$ requires

$$\dot{v} \gtrsim \dot{v}_c = \frac{E_b}{Mw} = 1.7 \times 10^{17}\ \text{m}\,\text{s}^{-2} \quad (E_b = 3.8\ \text{meV},\ w = 4\ \text{nm}), \tag{S31}$$

and $2.8 \times 10^{16}\,\text{m}\,\text{s}^{-2}$ for the reference ring of the main text ($E_b = 0.95\,\text{meV}$, $w = 6\,\text{nm}$), far above the $10^{10}$–$10^{12}\,\text{m}\,\text{s}^{-2}$ of current-driven skyrmions.

**Thiele dynamics with a bound exciton.** AFM skyrmions experience no Magnus force. For elliptical AFM skyrmions with semi-axes $a$ and $b$, driven by a current with spin polarization $\mathbf{S}_p = (\cos\theta_{js}, \sin\theta_{js})$, the Thiele equation reads[14]

$$-\alpha\mathcal{D} \cdot \mathbf{v} + \mathcal{B} \cdot \mathbf{S}_p - \frac{M}{\tau_m}\mathbf{v} = 0, \tag{S32}$$

where the last term is the drag of the bound exciton (momentum relaxation time $\tau_m$), which the trap transmits to the skyrmion. Without this term, the Hall angle vanishes for currents polarized along the ellipse axes and reaches a maximum of $6.4^\circ$ for $b/a = 0.8$. The dissipative coefficient of the skyrmion is $\alpha\mathcal{D} \approx \alpha\,\frac{\mu_s}{\gamma A_{\text{cell}}} \cdot 2 \cdot \frac{\pi^2}{8}$ per unit of the dimensionless tensor. For typical parameters ($\mu_s = 3\mu_B$ per site, $a_{\text{lat}} \approx 0.3\,\text{nm}$) and $\alpha = 0.1$–$0.3$, it exceeds the exciton drag ($\tau_m = 0.1$–$1\,\text{ps}$) by a factor of 70–2000. The exciton therefore reduces the skyrmion velocity by at most 1.5% and the maximum Hall angle by at most $0.2^\circ$. For larger skyrmions, $\mathcal{D}$ grows with the wall length, and the effect becomes even smaller. The exciton thus follows the trajectory of the AFM skyrmion, with Hall angle and velocity oscillating with the current direction as in ref 14.

**Symmetry during motion.** The protection of the doublets (Section S9) requires a rotation axis of the texture. Within the Thiele description the texture moves rigidly and keeps its shape. In addition, a moving AFM skyrmion contracts along $\mathbf{v}$ by the factor $\sqrt{1 - v^2/c^2}$, with $c$ the magnon velocity. This contraction is a linear map and commutes with the inversion $\mathbf{r} \to -\mathbf{r}$, so a texture with a twofold axis, such as an elliptical AFM skyrmion, keeps this axis for any direction of motion. Moreover, the relative contraction is only $1.6 \times 10^{-2}$, $2.5 \times 10^{-3}$ and $6 \times 10^{-4}$ at $v = 355\,\text{m/s}$ for $c = 2$, 5 and $10\,\text{km/s}$, respectively, and thus negligible in any case.

# S14 Numerical methods

Unless stated otherwise, calculations use $M = 1.01\,m_0$ ($\hbar^2/M = 75.4\,\text{meV}\,\text{nm}^2$), $R_0 = 20\,\text{nm}$ and the profile of eq S2. Radial problems are discretized with second-order finite differences in the variable $u = \sqrt{R}\,\psi$ on $N = 1500$–$12000$ points up to $R_{\text{max}} = 120$–$300\,\text{nm}$, with Dirichlet boundaries, and the lowest eigenvalues are obtained by shift-invert Lanczos diagonalization. Two-dimensional problems (Section S9) use $N = 600$–$700$ radial points times angular harmonics $|\ell| \le 10$, with angular Fourier components evaluated on 128 azimuths. We checked convergence by varying $N$ (3000 to 6000; 700 to 1000), $R_{\text{max}}$ (120 to $200\,\text{nm}$) and the harmonic cutoff (10 to 14); level differences change by less than $0.02\,\mu\text{eV}$. The Python scripts are:

| | |
| --- | --- |
| `afm_ring.py`, `fig2_pro.py` | incommensurate ring, AFM vs FM (Figure 2) |
| `comm_ring.py` | two-component Kramers-pair problem (Table S2) |
| `comm_full.py`, `fig3_pro.py` | four-state model, vorticity (Figure 3, Table S8) |
| `comm_V.py`, `comm_V_fig.py` | structural valley mixing (Figure S2) |
| `comm_V_map.py`, `comm_V_map2d.py` | valley-mixing map (Figure S3) |
| `comm_delta.py` | residual imbalance (Table S5) |
| `ellipse.py`, `ellipse_fig.py` | deformed walls (Figure S4) |
| `deform_table.py` | symmetry of deformed walls (Table S6) |
| `gradient_term.py` | gradient correction, incommensurate ring (Section S4) |
| `gradient_comm.py` | effective mismatch (Table S4) |
| `comm_optics_real.py`, `fig4_pro.py` | optical weights (Figure 6) |
| `fig4_halfflux.py` | ring ground state in real space (Figure 4) |
| `detune2d.py`, `fig1b_scan_real.py` | mismatch from commensurability (Table S3) |
| `fig1_split.py` | regime map (Figure S1) |
| `cone_scan.py`, `fig_cone.py` | conical intersection on a strain–twist grid (Figure 5) |
| `thiele_exciton.py` | Thiele dynamics with exciton drag (Section S13) |
| `fig7_window.py` | design window (Figure 7 of the main text) |
| `window_gamma.py` | window versus linewidth (Figure S5) |
| `ensemble.py`, `ensemble_fig.py` | size dispersion (Figure S6) |
| `ix_table.py` | representative heterobilayers (Table S7) |
| `continuum_afm_sk.py`, `fig_generic_afm.py` | continuum AFM skyrmions (Figure 8 of the main text) |
| `pubstyle.py` | common plot style of Figures 2, 3, 5 and 6 |



\end{document}